\documentclass[aoas]{imsart}

\RequirePackage{amsthm,amsmath,amsfonts,amssymb,bm}
\RequirePackage[authoryear]{natbib}
\RequirePackage[colorlinks,citecolor=blue,urlcolor=blue]{hyperref}
\RequirePackage{graphicx}
\RequirePackage{booktabs}
\RequirePackage{xcolor}
\RequirePackage{adjustbox}
\RequirePackage{comment}
\RequirePackage{float}
\RequirePackage{chngcntr}
\counterwithout{equation}{section}

\startlocaldefs
\newcommand{\std}{\operatorname{std}}
\newcommand{\cor}{\operatorname{cor}}
\newcommand{\sd}{\operatorname{sd}}
\newcommand{\IS}{\mathrm{IS}}
\newcommand{\RIS}{\mathrm{RIS}}
\numberwithin{equation}{section}
\theoremstyle{definition}
\newtheorem{remark}{Remark}

\newcommand{\bfeta}{\bm{\eta}}
\newcommand{\bfmu}{\bm{\mu}}
\newcommand{\bfx}{\bm{x}}
\newcommand{\bfz}{\bm{z}}
\newcommand{\bfgamma}{\bm{\gamma}}
\newcommand{\bfbeta}{\bm{\beta}}
\newcommand{\bfpsi}{\bm{\psi}}
\newcommand{\bfphi}{\bm{\phi}}
\newcommand{\bfxi}{\bm{\xi}}
\newcommand{\bftau}{\bm{\tau}}
\newcommand{\bfalpha}{\bm{\alpha}}
\newcommand{\one}{\bm{1}}
\newcommand{\M}{\mathbf{M}}
\newcommand{\W}{\mathbf{W}}
\newcommand{\U}{\mathbf{U}}
\newcommand{\D}{\mathbf{D}}
\newcommand{\R}{\mathbf{R}}
\newcommand{\Q}{\mathbf{Q}}
\newcommand{\Z}{\mathbf{Z}}
\newcommand{\I}{\mathbf{I}}
\newcommand{\BAR}{\mathrm{BAR}}
\newcommand{\IR}{\mathrm{IR}}
\newcommand{\TP}{\mathrm{TP}}
\newcommand{\SP}{\mathrm{SP}}
\newcommand{\PAP}{\mathrm{PAP}}
\newcommand{\logitinv}{\operatorname{logit}^{-1}}
\newcommand{\diag}{\operatorname{diag}}
\newcommand{\Normal}{\mathcal{N}}
\newcommand{\HalfNormal}{\mathcal{N}^{+}}
\newcommand{\Rhat}{\widehat{R}}
\endlocaldefs

\begin{document}

\begin{frontmatter}
\title{Can a post-disaster survey see local differences? A Hurricane Helene case study combining Bayesian spatially varying latent effects and evacuation modeling}

\begin{aug}
\author[A]{\fnms{Jayaditya}~\snm{Nath}}
\author[A]{\fnms{Christopher K.}~\snm{Wikle}}
\author[A]{\fnms{Scott H.}~\snm{Holan}}
\author[C]{\fnms{Jennifer M.}~\snm{First}}

\address[A]{Department of Statistics and Data Science,
University of Missouri}

\address[C]{School of Social Work, University of Missouri}
\end{aug}

\begin{abstract}
Hurricane Helene caused severe inland flooding across Southern Appalachia in September 2024, raising questions about who evacuated and whether the reasons differed across counties. Surveys conducted after disasters can help answer these questions, but often rely on online panels without random sampling and have few respondents per county. We analyze a survey of 1,300 adults across 48 counties, with a median of 12 respondents per county, using a Bayesian spatial structural equation model. The model relates evacuation to threat perception, trust in warnings and protective action readiness, allowing their effects to vary spatially, and conditions on the variables used to construct the survey weights. A simulation based on the survey itself shows that average effects of the latent factors on evacuation are recovered well, whereas small differences across counties are harder to recover. Conditioning also gives better calibrated credible intervals than weighting the likelihood under the simulated sampling mechanism. In the Helene data, protective action readiness is most strongly associated with evacuation and accounts for much of its association with warning information. Trust in warnings is negatively associated with evacuation after accounting for readiness and threat perception. We find little evidence of spatial variation in these relationships, which reflects what a survey of this design and size can detect rather than an absence of differences across counties.
\end{abstract}


\end{frontmatter}

\section{Introduction}
\label{sec:intro}

Hurricane Helene made landfall in the Big Bend region of Florida as a Category 4 hurricane late on 26 September 2024. As it moved inland, its remnants produced extreme rainfall and flooding across North Carolina, South Carolina, Georgia, Tennessee and Virginia. Helene caused at least 175 direct deaths and an estimated \$78.7 billion in damage in the United States, and it was the most devastating natural disaster in the history of western North Carolina \citep{hagen2025helene}. Much of the harm came from inland flash and river flooding in Southern Appalachia, where more than 120 deaths were confirmed across western North Carolina, eastern Tennessee and southwestern Virginia, and long power outages, communication failures and disrupted access to transport, health care, food and water followed \citep{first2026}. These locations are far from the coast, and interviews after the storm found that urgent official warnings often did not translate into a sense of personal risk \citep{siegfried2026}. This makes it important to understand who evacuated, who did not, and whether the reasons differed from place to place.

Understanding of evacuation behavior comes mostly from surveys of residents after a storm. The protective action decision model \citep[PADM,][]{lindell2012} explains protective action through people's perceptions of the threat, the available protective actions, and the authorities and other sources that issue warnings, including how much they trust them. Reviews of many such surveys from the PADM perspective find that official warnings, expected personal impacts and risk perception consistently predict evacuation \citep{huang2016,thompson2017}, as does having an evacuation plan \citep{thompson2017}. In the meta-analysis of \citet{huang2016} demographic characteristics had weaker effects, although \citet{thompson2017} found several demographic indicators to be consistent predictors. Emergency managers also want answers to local questions, such as which counties had lower evacuation rates than expected and whether trust in warnings matters more in some counties than in others.

Locations also differ in how much a hazard harms them. Social vulnerability describes how the characteristics of people and communities shape their susceptibility to harm and their ability to respond to a hazard, separately from their physical exposure to it \citep{cutter2003}. Low income, older age and poor housing are among the characteristics most often used to measure social vulnerability \citep{cutter2003,flanagan2011}, and lack of a vehicle, which is part of the U.S. Centers for Disease Control (CDC) Social Vulnerability Index \citep{flanagan2011}, directly limits the ability to evacuate. A recent study of health impacts of Helene flooding in Southern Appalachia linked survey responses to such county indicators \citep{first2026}. Since the study included fewer than 30 counties, it treated county-level conditions as fixed covariates in a single-level regression and suggests the need for multilevel or spatial models to distinguish individual and community influences.

Answering these questions requires a model that addresses four challenges. Each has been studied extensively on its own, but they are rarely addressed together. First, the main predictors are latent and measured through ordinal items, with arbitrary scales and measurement error that can affect their estimated effects \citep{bollen1989}. Second, the sample is not a simple random sample, raising the question of whether to use survey weights or condition on the variables that drive selection \citep[see][]{pfeffermann1993,little2004,gelman2007,savitsky2016,parker2023}. Third, county-level differences require a spatial prior, such as the Besag model and its scaled variants \citep{besag1991,sorbye2014,riebler2016} or a Moran eigenvector basis \citep{hughes2013,murakami2017}. Fourth, allowing latent factor effects to vary spatially \citep{wikle1998hierarchical,gelfand2003} introduces products of uncertain latent factors and county-level effects, while spatial random effects can also influence the estimation of fixed effects \citep{reich2006,hodges2010,paciorek2010}. Although spatial factor models and spatial structural equation models have been developed \citep{wangwall2003,liu2005}, they generally do not jointly address spatially varying effects of latent factors and unequal-probability sampling.

To illustrate the practical applicability of our proposed model, we use an online survey of $n = 1300$ adults in $S = 48$ mountain and inland counties affected by Helene, which asked about the warnings they received, their perception of the threat, their trust in warnings, the protective actions they took, and whether they evacuated. This corresponds to a median of $12$ respondents per county, with fewer than five respondents in $15$ counties. With so few respondents per county, it is not clear which parts of such a model the data can support. Fitting the model to the survey cannot answer this, because convergence and posterior predictive checks show whether the model fits the data, not whether its estimates are close to the truth. For this reason, we carry out an empirical simulation study built from the survey itself before we interpret the real data results. The simulation keeps the survey's covariates, items, county variations, spatial patterns and weight variability, and generates new responses from a “known truth.” We prefer this to a simulation from invented data because what the model can identify depends on these particular features, such as the uneven spread of respondents over counties and the shape of the county map, and an invented design could make the model look better or worse than it is for this survey. Although the simulation findings apply most directly to surveys of similar size and structure, the broader question of what can reliably be learned from geographically sparse survey data arises in many applications.

Our work addresses this question in the context of evacuation modeling and makes three main contributions.

\begin{enumerate}
\item We propose a Bayesian spatial latent variable model for evacuation surveys. The model incorporates correlated latent factors, county-level spatial effects on intercepts and latent factor coefficients, and county-level covariates that explain part of this variation. We consider two spatial priors, a scaled Moran eigenvector basis, and a scaled intrinsic conditional autoregressive (ICAR) prior. In both, a single estimated parameter controls how much counties differ from one another for each spatial effect in the model.

\item Before interpreting the results, we show how to check which parts of such a model the given survey can actually support. Using a simulation designed from the survey itself, we find that the model recovers the average effects of the latent factors reliably when it conditions on the design variables, and that conditioning gives better calibrated intervals and county maps than weighting the likelihood. The simulation also emphasizes that county effects are better recovered when they are large compared to the noise in each county and only partly when they are small, as they appear to be in the Helene data. This gives concrete evidence for reporting and interpreting county maps from post-disaster surveys.

\item We apply the model to the Hurricane Helene survey and identify how the drivers of evacuation function together. Protective action readiness is the strongest driver of evacuation, and warning information raises evacuation mainly by prompting people to prepare. Trust in warnings has a clear negative effect once threat perception and readiness are held fixed, so the three factors play different roles. Young, less educated and lower income residents trust warnings least, which helps to identify the groups where warning messages should reach more targetedly. Across counties, the model distinguishes the differences that the survey can support from those it cannot, finally to find if any of the counties clearly stand out from the others.
\end{enumerate}

Section~\ref{sec:data} describes the survey. Section~\ref{sec:model} presents the model. Section~\ref{sec:simulation} summarizes what the simulation shows about identification. Section~\ref{sec:results} reports the results for Hurricane Helene, and Section~\ref{sec:discussion} discusses the findings. The Supplementary Material gives the full simulation design and results, the construction of the spatial bases and additional real data results.

\section{The Hurricane Helene survey}
\label{sec:data}

\subsection{Sample and weights}
\label{sec:sample}

The data come from an online survey of adults aged 18 and over living in mountain and inland communities of the Southeast U.S. that were affected by Hurricane Helene on 26 to 28 September 2024. The survey was conducted by the University of Missouri with funding from the National Science Foundation, and respondents were recruited and compensated through Marketing Systems Group. The survey took about 10 to 15 minutes to complete and asked about the warnings and information respondents received, how they perceived the flood threat, their trust in warnings, the protective actions they took and the barriers they faced, together with demographic information. Responses were anonymous.

The survey has $n = 1300$ respondents, indexed by $i = 1,\dots,n$. They live in $S = 48$ counties in North Carolina, South Carolina, Georgia, Tennessee and Virginia, indexed by $c = 1,\dots,S$. We write $c(i)$ for the county of respondent $i$ and $n_c$ for the number of respondents in county $c$. The number of respondents per county ranges from $1$ to $114$, with a median of $12$. Fifteen counties have fewer than five respondents, while the six largest counties, in the Atlanta, Charlotte, Greenville and Spartanburg areas and Sullivan County, Tennessee, contain $47\%$ of the sample. See Figure \ref{fig:map}a for a map of the counties and number of respondents per county.  Each respondent has a survey weight $w_i > 0$. The weights were raked to population margins of age by sex, ethnicity by sex, race by sex, education by sex, income and state. The weights are quite variable with the Kish unequal weighting effect \citep{kish1992},
\begin{equation}
\mathrm{UWE} = \frac{n\sum_{i=1}^n w_i^2}{\big(\sum_{i=1}^n w_i\big)^2},
\label{eq:uwe}
\end{equation}
being $3.5$. This means that a weighted analysis has about the precision of a simple random sample of around $1300/3.5 \approx 370$ people.

\subsection{Survey measures}
\label{sec:measures}

Three latent factors are considered here, and are defined in terms of ordinal items from the survey. The first, Threat perception (TP), is measured by four items on a five point scale from strongly disagree to strongly agree, for example “I thought that Hurricane Helene and related flooding risks could cause major damage to my home.” The second latent factor, labeled Trust in Warnings (SP), is measured by five items on the same scale, for example “I trusted emergency information (e.g., evacuation, risks) for Helene-related flooding threats when they were issued.” The third latent factor, Protective Action Readiness (PAP), is measured by six items on a four point scale from not at all to a great deal, for example “I had an evacuation/sheltering plan and designated safe location for Helene-related flooding.” The complete wording is given in Section S1 of the Supplement. We index items by $j = 1,\dots,J$, with $J = 15$, and write $y_{ij} \in \{1,\dots,K_j\}$ for the response of respondent $i$ to item $j$, where $K_j$ is the number of categories of item $j$. We write $\ell(j) \in \{\TP,\SP,\PAP\}$ for the factor that item $j$ is designed to measure.

The outcome $E_i \in \{1,\dots,4\}$ is the answer to “I evacuated the area to a safer location” during landfall, on the same four point scale as the protective action items, so $K_E = 4$.

Two observed respondent level variables also enter the model. Information received, $\IR_i$, is the standardized sum of how much weather information the respondent received from eleven sources, such as television, radio, wireless emergency alerts, social media, U.S. National Oceanic and Atmospheric Administration (NOAA) Weather Radio and people they know, each rated not at all, somewhat or a great deal. The vector $\BAR_i \in \mathbb{R}^{3}$ holds three standardized barrier indices, the share of barrier items the respondent endorsed in each of three groups, namely barriers of transport and mobility, barriers of warnings and information, and environmental and structural barriers. The design variables are collected in $\bfx_i \in \mathbb{R}^{P}$, with $P = 37$. It holds indicators for age group, sex, Hispanic ethnicity, race, education and income, the interactions of male sex with age, ethnicity, race and education, and indicators for state with North Carolina as the reference. These are the variables used to build the weights. Each column of the design matrix is centered at its sample mean. Centering helps in removing a strong posterior correlation between the outcome thresholds and the effects of small groups.

\subsection{County covariates}
\label{sec:countycov}

Two county covariates are used. The first is the percentage of households without a vehicle. The second is the 2022 overall Social Vulnerability Index \citep{flanagan2011,cdcsvi2022}, which summarizes socioeconomic status, household characteristics, minority status and housing and transportation. Both are standardized across the $48$ counties. We write $\bfz_c \in \mathbb{R}^{P_z}$, with $P_z = 2$, for the covariates of county $c$, and $\Z \in \mathbb{R}^{S\times P_z}$ for the matrix with rows $\bfz_c^\top$.

\begin{figure}[tb]
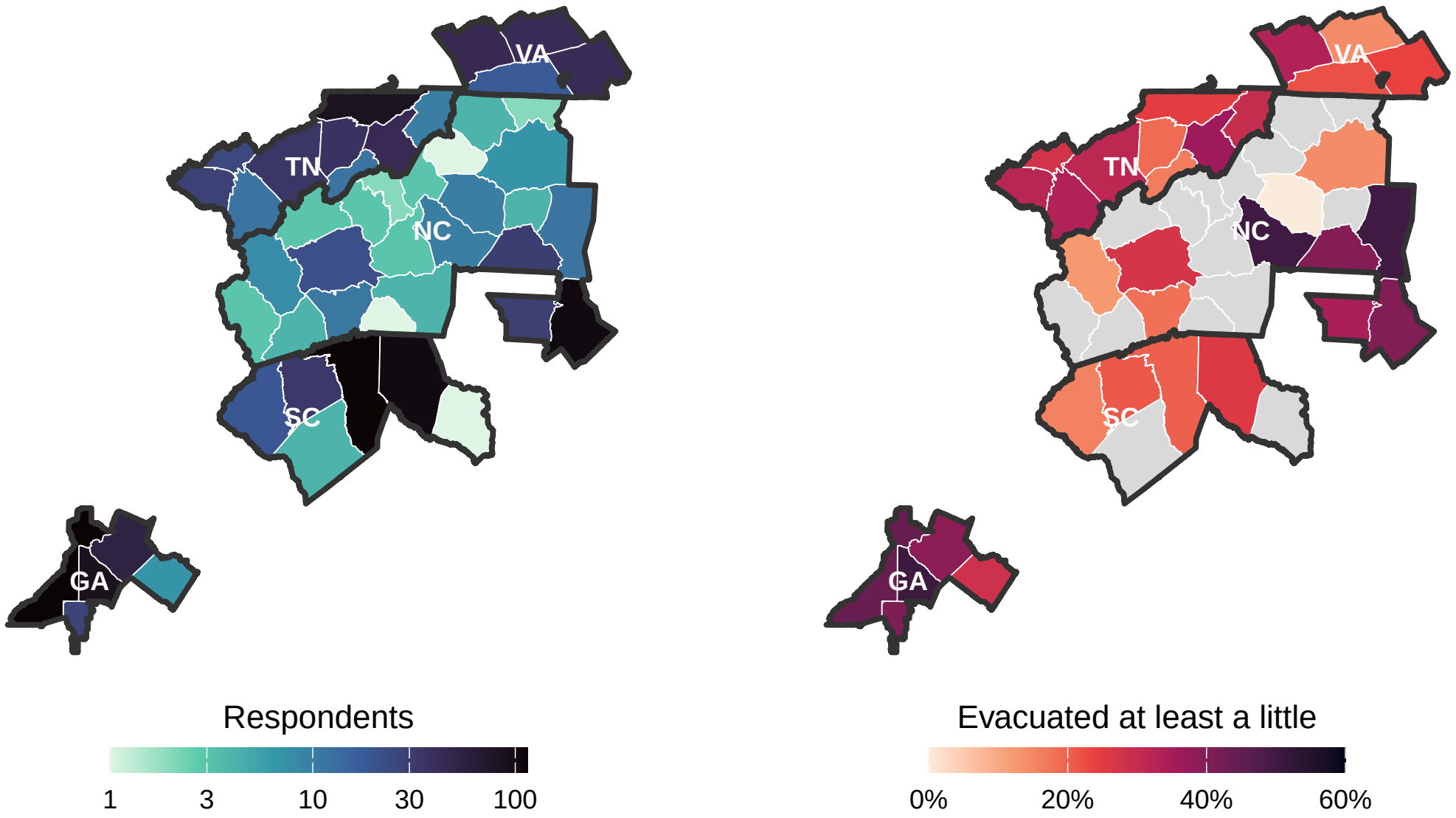

\centering
\begin{minipage}[t]{0.48\linewidth}
  \centering
  \includegraphics[width=\linewidth]{fig1a_respondents.png}\\[2pt]
  {\small (a) Respondents per county}
\end{minipage}\hfill
\begin{minipage}[t]{0.48\linewidth}
  \centering
  \includegraphics[width=\linewidth]{fig1b_evacuation.png}\\[2pt]
  {\small (b) Observed evacuation}
\end{minipage}
\caption{The 48 study counties, with state boundaries and state labels. The Georgia counties in the lower left are in the Atlanta area and do not share a border with the other study counties. (a) Number of survey respondents in each county, on a log scale. (b) Observed share of respondents in each county who evacuated at least a little. Counties with fewer than five respondents are shown in gray.}
\label{fig:map}
\end{figure}

Counties are neighbors if they share a border. We write $\W \in \{0,1\}^{S\times S}$ for the adjacency matrix, with $W_{cc'} = 1$ if counties $c$ and $c'$ are neighbors and $W_{cc} = 0$. One important detail to note here is that the five Georgia counties in the Atlanta area (Clayton, DeKalb, Fulton, Gwinnett and Walton) do not share a border with the other study counties. So, we connect them to the rest of the map with one additional edge, between Walton County, Georgia, and Oconee County, South Carolina, the closest pair of counties across the gap by centroid distance (124 km). This keeps the adjacency graph connected, which the scaled ICAR prior requires. Figure~\ref{fig:map} shows the study area, the number of respondents per county and the observed evacuation rate. The observed share who evacuated at least a little ranges from $0\%$ to $51\%$ among counties with at least five respondents, and is highest in the Atlanta and Charlotte areas. 

\section{A spatial latent variable model for evacuation}
\label{sec:model}

The model has three parts. A measurement model links the items to the latent factors (Section~\ref{sec:meas}). A latent factor model explains the factors by information, demographics and county effects (Section~\ref{sec:struct}). An outcome model links evacuation to the factors, with effects that may change from county to county (Section~\ref{sec:outcome}). Section~\ref{sec:spatial} lists the two spatial priors, Section~\ref{sec:design} explains how the design is handled, and Section~\ref{sec:priors} gives the priors and the computation details.

\subsection{Measurement model}
\label{sec:meas}

Let $\bfeta_i = (\eta_{i\TP},\eta_{i\SP},\eta_{i\PAP})^\top \in \mathbb{R}^3$ be the latent factors associated with respondent $i$. Each item follows a graded response model \citep{samejima1969},
\begin{equation}
\Pr(y_{ij} \ge k \mid \bfeta_i, \omega_i) = \logitinv\Big(\lambda_j\,\eta_{i\ell(j)} + \sum_{\ell' \ne \ell(j)} \chi_{j\ell'}\,\eta_{i\ell'} + \delta_j\,\omega_i - \kappa_{j,k-1}\Big), \; k = 2,\dots,K_j .
\label{eq:grm}
\end{equation}
Here, $\eta_{i\ell}$ is the element of $\bfeta_i$ for factor $\ell$, and $\ell(j)$ is the factor that item $j$ is designed to measure. So $\eta_{i\ell(j)}$ is respondent $i$'s score on the factor of item $j$, with the sum running over the other two factors $\ell'$. Also, $\lambda_j > 0$ is the loading of item $j$ on its own factor and $\kappa_{j,1} < \dots < \kappa_{j,K_j-1}$ are its thresholds. The two other terms are needed because some items do not measure only one factor.

\paragraph{Targeted cross-loadings} The cross-loading $\chi_{j\ell'}$ is the loading of item $j$ on a factor $\ell' \ne \ell(j)$ that it was not designed to measure. Most of these are fixed at zero. We let them be nonzero only for three items whose wording points to trust in warnings as well as their own factor. Two threat perception items ask about the area rather than the respondent (“likely to happen in my area” and “catastrophic destruction to my area”), and judging the risk to an area depends on believing the forecasts for it. One protective action item (“I made sure my car has a full tank of gas”) is a low cost step that people take when they believe a forecast. Following the idea in Bayesian structural equation modeling that loadings otherwise fixed at zero can instead be given informative priors \citep{muthen2012}, these three loadings get a weakly informative $\Normal(0, 0.5^2)$ prior, and all other cross-loadings are fixed at zero. Allowing all cross-loadings at once is not identifiable in our data as in a first fit with all cross-loadings, the threat perception and protective action factors traded places across MCMC chains (Supplement, Section S11). \citet{muthen2012} give all cross-loadings small-variance priors instead, and \citet{asparouhov2015} discuss the choice of prior variance and of model selection tools when many cross-loadings are estimated.

\paragraph{Method factor} The first two trust items have almost the same wording. They share variation beyond trust, which a single factor cannot explain. We add a method factor $\omega_i \sim \Normal(0,1)$, independent of $\bfeta_i$, with a common loading $\delta_j = \delta \ge 0$ for these two items and $\delta_j = 0$ for all other items \citep{podsakoff2003}. A single loading is used because separate loadings for a two-item method factor are only weakly identified.

\subsection{Latent factor model}
\label{sec:struct}

The three factors are drawn jointly as
\begin{equation}
\bfeta_i \mid \bfmu_i, \R \sim \Normal_3(\bfmu_i, \R),
\label{eq:struct}
\end{equation}
where
\begin{equation}
\mu_{i\ell} = U_{c(i)\ell} + a_\ell\,\IR_i + \bfx_i^\top \bfgamma_\ell,
\nonumber
\end{equation}
for $\ell \in \{\TP,\SP,\PAP\}$.  Here $U_{c(i)\ell}$ is the effect on factor $\ell$ of county $c(i)$ where the respondent $i$ lives, $a_\ell$ is the effect of information received, $\bfgamma_\ell \in \mathbb{R}^{P}$ holds the effects of the design variables, and $\R^{3\times 3}$ is the residual covariance matrix of the factors. Note, the factors are identified only up to location and scale, because the likelihood is unchanged when $\eta_{i\ell}$ is multiplied by a constant and $\lambda_j$ divided by it, or when a constant is added to $\eta_{i\ell}$ and the thresholds are shifted to match. For identification, we omit the factor intercepts and fix the residual variances at one, so that $\R$ is a correlation matrix. Its off diagonal elements allow the factors to remain correlated after the covariates are taken into account. Our simulation shows that setting $\R = \I_3$ when the factors are in fact correlated moves part of the effect of protective action into the effect of threat perception (Section~\ref{sec:simulation}).

\subsection{Outcome model with county varying effects}
\label{sec:outcome}

Evacuation follows a cumulative logit model,
\begin{equation}
\Pr(E_i \ge k \mid \bfeta_i) = \logitinv(\vartheta_i - \kappa^{E}_{k-1}), \qquad k = 2,\dots,K_E,
\label{eq:outcome}
\end{equation}
with thresholds $\kappa^E_1 < \kappa^E_2 < \kappa^E_3$ and linear predictor
\begin{equation}
\vartheta_i = \phi_{c(i)} + \sum_{\ell} \big(b_\ell + D_{c(i)\ell}\big)\,\eta_{i\ell} + b_{\IR}\,\IR_i + \BAR_i^\top \bm{b}_{\BAR} + \bfx_i^\top \bfgamma_y + \bfz_{c(i)}^\top \bfbeta_z .
\label{eq:linpred}
\end{equation}
Here $\phi_{c(i)}$ is the respondent $i$'s county intercept of evacuation, $b_\ell$ is the average effect of factor $\ell$, and $D_{c(i)\ell}$ is how much the effect of factor $\ell$ in that county differs from $b_\ell$, so that the effect of factor $\ell$ for respondent $i$ is $b_\ell + D_{c(i)\ell}$. The remaining terms are the effect $b_{\IR}$ of information received, the effects $\bm b_{\BAR}\in\mathbb{R}^3$ of the barriers, the effects $\bfgamma_y \in \mathbb{R}^{P}$ of the design variables and the effects $\bfbeta_z \in \mathbb{R}^{P_z}$ of the county covariates.

\subsection{County effects and their spatial priors}
\label{sec:spatial}

The model contains three kinds of county effects, the intercepts $U_{c\ell}$ of the three factors in (\ref{eq:struct}), the evacuation intercept $\phi_c$ in (\ref{eq:linpred}), and the departures $D_{c\ell}$ of the three factor effects in (\ref{eq:linpred}), for counties $c = 1,\dots,S$. With a median of $12$ respondents in a county (and fewer than five in $15$ counties), direct estimation of county effects leads to noisy estimates.  Because neighboring counties are likely to be similar, we use spatial priors that let them borrow strength from each other. We collect the county effects in two matrices. The matrix $\U \in \mathbb{R}^{S\times 4}$ has the factor intercepts $\U_{\cdot\ell} = (U_{1\ell},\dots,U_{S\ell})^\top$ in its first three columns and $\bfphi = (\phi_1,\dots,\phi_S)^\top$ in its fourth. The matrix $\D \in \mathbb{R}^{S\times 3}$ has columns $\D_{\cdot\ell} = (D_{1\ell},\dots,D_{S\ell})^\top$, and we call each column a ``county field''.

The departures are partly explained by the county covariates,
\begin{equation}
\D_{\cdot\ell} = \Z\,\bfxi_\ell + \bm{r}_\ell,
\qquad \ell \in \{\TP,\SP,\PAP\},
\label{eq:slopecov}
\end{equation}
where $\bfxi_\ell \in \mathbb{R}^{P_z}$ holds the effects of vehicle access and social vulnerability on the effect of factor $\ell$, and $\bm r_\ell \in \mathbb{R}^S$ is a residual county field. We require $\bm r_\ell$ to be orthogonal to the columns of
\begin{equation}
\mathbf{X}_s = [\one, \Z] \in \mathbb{R}^{S\times(P_z+1)},
\label{eq:Xs}
\end{equation}
where $\one$ is the $S$-vector of ones. Then $b_\ell$ is the county average effect, $\bfxi_\ell$ captures all variation that lines up with the covariates, and $\bm r_\ell$ captures the rest. This is the restriction used in restricted spatial regression \citep{reich2006,hughes2013}, whose effect on inference has been studied by \citet{hanks2015} and \citet{khan2022}. Here we use it only to give $b_\ell$ and $\bfxi_\ell$ a clear interpretation. The evacuation intercept field $\bfphi$ is not restricted in this way, so part of the effect of a county covariate can be absorbed by $\bfphi$ \citep{reich2006,hodges2010,paciorek2010}. Studies 5 and 6 of the simulation show that $\bfbeta_z$ is recovered well under this specification when the county varying effects are included, with coverage $0.94$, but that its coverage falls to $0.66$ when varying effects that exist are left out, and that it is also biased when a county covariate is omitted (see Section~\ref{sec:simresults} and Supplement, Sections S8 and S9).

Finally, it remains to assign priors for the seven county fields, the four columns of $\U$ and the three residual fields $\bm r_\ell$. We consider two alternative prior choices for this study. The main analysis uses a scaled Moran eigenvector basis, and a scaled intrinsic conditional autoregressive (ICAR) prior is used as a check that whether the conclusions depend on this choice. Both consider each field as a fixed pattern multiplied by a scale parameter that is learned from the data.

We first describe the Moran eigenvector basis and its use to specify the county fields.
Let $\mathbf{P} = \I_S - S^{-1}\one\one^\top$ be the $S\times S$ centering matrix. The doubly centered adjacency matrix has the eigendecomposition
\begin{equation}
\mathbf{P}\W\mathbf{P} = \sum_{k=1}^{S} \nu_k\,\bm m_k \bm m_k^\top,
\qquad \nu_1 \ge \nu_2 \ge \dots \ge \nu_S,
\label{eq:eigen}
\end{equation}
where $\bm m_k \in \mathbb{R}^S$ are orthonormal eigenvectors and $\nu_k$ are the eigenvalues. The Moran's $I$ statistic \citep{moran1950} of $\bm m_k$ is proportional to $\nu_k$, so the leading eigenvectors are the smoothest patterns on the map \citep{dray2006}. We keep the $q = 11$ eigenvectors with Moran's $I$ above $0.3$ and write $\M = [\bm m_1,\dots,\bm m_q] \in \mathbb{R}^{S\times q}$ and $\bm\Lambda = \diag(\nu_1,\dots,\nu_q)$. The threshold of $0.3$ keeps the clearly smooth patterns, which hold $87\%$ of the positive spectrum, and the rank changes little for thresholds between $0.2$ and $0.5$ (Supplement, Section S2). The intercept fields are
\begin{equation}
\U_{\cdot m} = \tau_m\,\M\bm\Lambda^{1/2}\bfpsi_m,
\qquad \bfpsi_m \sim \Normal_q(\bm 0, \I_q),
\qquad m = 1,\dots,4,
\label{eq:basisU}
\end{equation}
where $\tau_m > 0$ is the scale of field $m$, estimated with the other parameters. Smoother patterns receive larger coefficients, as in \citet{murakami2017}. \citet{hughes2013} use a similar basis but give the coefficients the prior precision $\kappa\,\M^\top\Q\M$, the ICAR precision restricted to the span of $\M$. We instead use independent coefficients with variances proportional to the eigenvalues. As $\one^\top\M = \bm 0^\top$, every field sums to zero over counties.

For the residual fields $\bm r_\ell$ we build a second basis in the same way from the matrix $\mathbf{P}_s\W\mathbf{P}_s$, where
\begin{equation}
\mathbf{P}_s = \I_S - \mathbf{X}_s(\mathbf{X}_s^\top\mathbf{X}_s)^{-1}\mathbf{X}_s^\top .
\label{eq:Ps}
\end{equation}
We keep the $q_s = 11$ eigenvectors of $\mathbf{P}_s\W\mathbf{P}_s$ with Moran's $I$ above $0.3$, which have Moran's $I$ between $0.30$ and $1.08$, and collect them in $\M_s \in \mathbb{R}^{S\times q_s}$, with eigenvalues in $\bm\Lambda_s$. Then
\begin{equation}
\bm r_\ell = \sigma_\ell\,\M_s\bm\Lambda_s^{1/2}\bfalpha_\ell,
\qquad \bfalpha_\ell \sim \Normal_{q_s}(\bm 0, \I_{q_s}),
\label{eq:basisD}
\end{equation}
where $\sigma_\ell > 0$ is the scale of the residual field of factor $\ell$, also estimated with the other parameters. The columns of $\M_s$ are orthogonal to $\one$ and $\Z$, so (\ref{eq:basisD}) meets the restriction above.

We next discuss the scaled ICAR prior used as an alternative specification for the county field. Let $\Q = \diag(\W\one) - \W$ be the $S\times S$ graph Laplacian. A field $\bm v \in \mathbb{R}^S$ follows the ICAR prior of \citet{besag1991} if
\begin{equation}
p(\bm v) \propto \exp\Big\{-\frac12\sum_{c \sim c'}(v_c - v_{c'})^2\Big\} = \exp\Big(-\frac12\,\bm v^\top\Q\bm v\Big),
\qquad \sum_{c=1}^S v_c = 0,
\label{eq:icar}
\end{equation}
where $c \sim c'$ means that $c$ and $c'$ are neighbors. The marginal variances of $\bm v$ depend on the graph. Following \citet{sorbye2014}, we divide by $s^{1/2}$, where $s$ is the geometric mean of the marginal variances of $\bm v$ under the sum to zero constraint. These variances are the diagonal of the generalized inverse of $\Q$, so $s$ is calculated exactly from the adjacency graph and does not depend on the data (Supplement, Section S2). The scaled field has a typical marginal variance of one, so its scale parameter means the same thing on any graph \citep{riebler2016}. Under this prior the fields are
\begin{equation}
\U_{\cdot m} = \tau_m\,s^{-1/2}\bm v_m,
\qquad
\bm r_\ell = \sigma_\ell\,s^{-1/2}\,\mathbf{P}_s\bm v^{D}_\ell,
\label{eq:icarfields}
\end{equation}
with independent ICAR fields $\bm v_m$ and $\bm v^D_\ell$. The projection $\mathbf{P}_s$ makes $\bm r_\ell$ orthogonal to $\one$ and $\Z$, as the restriction requires.

\begin{remark}
In both priors the pattern is fixed, by $\M\bm\Lambda^{1/2}$ or by $s^{-1/2}$ times an ICAR field, and the scale $\tau_m$ or $\sigma_\ell$ sets the standard deviation of the field. Only the ICAR pattern is standardized to a typical marginal variance of one, so the scales of the two priors are not directly comparable. A fixed scale is not enough here. In the simulation, fixing $\tau_m = 1$ gave fields four to ten times larger than the data support and the sampler did not converge (Supplement, Section S7).
\end{remark}

\subsection{Handling the sampling design}
\label{sec:design}

The Helene survey sample considered in this study is not a simple random sample. Some groups of people are more likely to be in the sample compared to the others, and the survey weights $w_i$ correct for this. Thus, the weighted summaries describe the population rather than the sample. A model fitted to such data has to account for the unequal selection probabilities, because otherwise the estimates might be biased. In the literature, there are multiple common approaches to deal with this. First, one can weight the likelihood, exponentiating each respondent's contribution to the likelihood by a scaled weight, so that the groups that are under-represented in the sample count for more \citep{savitsky2016,parker2023}. The second approach conditions on the variables used to build the weights, as in the model-based approaches to survey inference \citep{little2004,gelman2007,gelmanlittle1997}. If selection depends only on these variables, the distribution of the responses conditioned on them is similar in the sample as in the population, so a model that conditions on them needs no weights \citep{pfeffermann1993}. For a comprehensive discussion of these and other approaches, see \citet{parker2023} and the references therein. The weights of the Helene survey were built from the demographic variables $\bfx_i$ (Section~\ref{sec:sample}), consequently we take the second approach and include $\bfx_i$ in every part of the model. Our simulation shows that weighting the likelihood gives narrow intervals and less accurate county maps (see Section~\ref{sec:simresults}).

\subsection{Priors and computation}
\label{sec:priors}

The item thresholds are written as a first value plus positive increments, and the outcome thresholds are constrained to be increasing. Unless stated otherwise,
\begin{equation}
\begin{gathered}
\lambda_j \sim \HalfNormal(1,1), \qquad \chi_{j\ell'} \sim \Normal(0, 0.5^2), \qquad \delta \sim \HalfNormal(0,1),\\
a_\ell,\ b_\ell,\ b_{\IR} \sim \Normal(0,1), \qquad \bfgamma_\ell,\ \bfgamma_y,\ \bm b_{\BAR},\ \bfbeta_z \sim \Normal(\bm 0, \I),
\qquad \R \sim \mathrm{LKJ}(2),\\
\tau_m \sim \HalfNormal(0,1), \qquad \sigma_\ell \sim \HalfNormal(0, 0.3^2), \qquad \bfxi_\ell \sim \Normal(\bm 0, 0.5^2\,\I),
\end{gathered}
\label{eq:priors}
\end{equation}
where $\HalfNormal(m,v)$ is a normal distribution with mean $m$ and variance $v$ truncated to the positive real line, and $\mathrm{LKJ}(2)$ is the prior of \citet{lewandowski2009}.

All these priors are weakly informative relative to the scale of the model. Each latent factor has a standard deviation of 1, and the outcome is modeled on the logit scale, where an effect of magnitude $2$ corresponds to a more than sevenfold change in the odds. Also, the positive loading constraints identify the direction of each factor, with the loading priors centered at one. again, the $\Normal(0,1)$ priors on the factor effects and the $\Normal(0,2.5^2)$ threshold priors therefore allow substantial variation while discouraging implausibly large values. Thresholds are ordered by definition, because a category probability is the difference between two neighboring cumulative probabilities and would otherwise be negative. For each item, the first threshold has a $\Normal(0, 2.5^2)$ prior and the gaps between consecutive thresholds have $\HalfNormal(0, 2.5^2)$ priors, so the prior is placed on the differences between ordered thresholds. The three evacuation thresholds $\kappa^E_k$ are ordered with independent $\Normal(0, 2.5^2)$ priors. Every category of every item and of the evacuation outcome is observed at least $38$ times, so these wide priors have little influence. Next, the scales $\tau_m$ and $\sigma_\ell$ have half-normal priors on the standard deviation rather than priors on the variance. Unlike the common inverse-gamma prior, whose density vanishes at zero, these priors do not push a scale away from zero \citep{gelman2006}. These priors have their mode at zero, favoring smaller county effects unless the data support greater variation, which is consistent with the principle underlying penalized complexity priors \citep{simpson2017}. Here, the prior on $\sigma_\ell$ is narrower than that on $\tau_m$, since a departure of $2\sigma_\ell=0.6$ would already change the average effect of a factor by approximately half. Finally, we assign an $\mathrm{LKJ}(2)$ prior \citep{lewandowski2009} to the residual correlation matrix $\R$, following the recommendation of \citet{carpenter2017} to use a shape parameter of at least one. Unlike a shape of one, which is uniform over correlation matrices, a shape of two favors smaller correlations and gives each correlation a marginal $90\%$ prior interval of $[-0.67,0.67]$ for three factors. We sample the Cholesky factor of $\R$ for numerical stability, as recommended by \citet{carpenter2017}.

The latent factors are sampled together with the parameters. The posterior is
\begin{equation}
p(\bm\theta, \bfeta, \bm\omega \mid \text{data}) \propto
\prod_{i=1}^{n}\Big[p(E_i \mid \bfeta_i, \bm\theta)\prod_{j=1}^{J} p(y_{ij} \mid \bfeta_i, \omega_i, \bm\theta)\,
\Normal_3(\bfeta_i \mid \bfmu_i, \R)\,\Normal(\omega_i \mid 0,1)\Big]\,p(\bm\theta),
\label{eq:posterior}
\end{equation}
where $\bm\theta$ collects all parameters and county fields. We fit the model in Stan \citep{carpenter2017} with four chains of $1000$ warm-up and $1000$ sampling iterations. We check convergence with the rank normalized $\Rhat$ and effective sample sizes \citep{vehtari2021}, divergent transitions and the energy diagnostic \citep{betancourt2016}. We check fit with posterior predictive checks \citep{gabry2019} and compare models by approximate leave one out cross validation \citep{vehtari2017}, following the workflow of \citet{gelman2020workflow}.

\section{Empirical simulation study}
\label{sec:simulation}

\subsection{Simulation design}
\label{sec:simdesign}

The simulation is designed specifically to ask which parts of the model in Section~\ref{sec:model} can be recovered from a survey with the size, sampling and geography of the Helene survey. To make the answer apply to these data, we build every simulated sample from the survey itself, so that it has the same covariates, items, county variation and patterns. For each study we first fit the generating model to the survey and fix the posterior means as the true parameter values, using posterior medians for the thresholds. The simulation is designed to study the spatial and structural parts of the model, so its generating and fitted models use the measurement model (\ref{eq:grm}) without cross-loadings or a method factor, with each item measuring only its own factor. The cross-loadings and method factor were added for the real data after posterior predictive checks showed they were needed (Section~\ref{sec:checks}), and they leave the average effects almost unchanged (Section~\ref{sec:effects}). The other priors are as in (\ref{eq:priors}).

From these true values, we build a population of about $50{,}000$ people by repeating each respondent in proportion to their survey weight. Survey weights account for differences in respondents’ representation in the target population, so that the weighted sample better reflects the region’s demographic composition. Each copy keeps the demographics, barriers and county of its respondent, and a small amount of noise is added to information received to avoid exact duplicates. We then draw the county fields at their true scales and generate latent factors, item responses and evacuation outcomes for every member of the population, so the true county fields and county effects are known exactly. Samples are drawn from this population in a way that mimics how the survey was collected. The survey came from an online panel, and its weights were raked to population margins of age, sex, ethnicity, race, education, income and state (Section~\ref{sec:sample}), which shows that the sample differed from the population on these variables. We therefore draw each sample with inclusion probabilities that depend on income and education, and tune the measure of the selection so that the sample weights have an unequal weighting effect (\ref{eq:uwe}) of $3.5$, as in the survey. Since selection depends only on variables in $\bfx_i$, the distribution of the responses given $\bfx_i$ is the same in the sample as in the population. A model that conditions on $\bfx_i$ then handles the design effect and needs no weights \citep{pfeffermann1993}, and we can compare it with weighting the likelihood \citep{savitsky2016} under selection as strong as in the real survey.

Samples have $n = 1300$, as in the survey, or $n = 5000$. Both use the same $48$ counties, but the larger samples have about four times as many respondents per county, with a median of about $36$ instead of about $10$. Comparing the two sizes shows which estimates are limited by the number of respondents. An estimate that improves at $n = 5000$ is limited by the number of respondents, while one that does not improve is limited by something more respondents in the same counties cannot fix, such as the small amount of variation across the counties or the small number of counties. Each model is fitted to ten samples per setting. As the recovery of a county field can depend on the particular field that was drawn, the later studies also re-sample the county fields four or five times with the same true parameters and fit ten samples to each draw, which gives $40$ or $50$ fits per model. With ten fits the Monte Carlo standard error of a coverage near $0.9$ is about $0.095$, and with $50$ it is about $0.04$.

Following \citet{morris2019}, we report the bias of the posterior mean and the coverage of $90\%$ credible intervals for each parameter of interest, together with the interval score of \citet{gneiting2007}, which also penalizes intervals that are too wide. Average effects are compared with the truth after a correction for the arbitrary scale of the latent factors. County fields are judged by their correlation with the true field, the slope of the estimate on the truth, where a slope below one means shrinkage, and Moran's $I$ as a measure of spatial autocorrelation for the whole map, computed at every posterior draw. Details are in Section S3 of the Supplement. We considered seven simulation studies, each motivated sequentially by the one before. They compare ways to handle the design, spatial priors, models with and without county varying effects, an omitted county covariate and, finally, correctly specified models with correlated factors. Table~\ref{tab:simsummary} summarizes the main findings from our extensive simulation studies, with full results provided in Sections S4 to S10 of the Supplement.

\begin{table}[tb]
\caption{\parbox[t]{\linewidth}{\raggedright\strut Summary of the evidence from the seven simulation studies, which are described in Section~\ref{sec:simdesign} and reported in full in Sections S4 to S10 of the Supplement. Each row is one quantity of the model. The second column says whether the quantity was recovered, and the third gives the main numbers and the studies they come from.\strut}}
\label{tab:simsummary}
\centering
\small
\begin{tabular}{p{0.32\linewidth} p{0.14\linewidth} p{0.44\linewidth}}
\toprule
Quantity & Recovered? & Main evidence \\
\midrule
Average effects $b_\SP$, $b_\PAP$, $b_{\IR}$ and paths $a_\ell$ & Yes & Small bias in every model that conditions on $\bfx_i$. Coverage near $0.9$ in most settings, but $0.70$ to $0.78$ when varying effects that exist are omitted (Study 5) and about $0.75$ for $b_\SP$ when a county covariate is omitted (Study 6). With $\R$ estimated, biases stay below $10\%$ of the true values. \\
Average effect $b_\TP$ & Only with $\R$ estimated & Overestimated by about its own value when $\R = \I_3$ is assumed. Bias $0.00$ and coverage $0.88$ (basis), $0.04$ and $0.84$ (ICAR) when $\R$ is estimated (Study 7). \\
Design handling & Conditioning & Pseudo-likelihood gave coverage of about $0.5$ and a county map with correlation $0.38$ against $0.68$ to $0.71$ (Study 1). \\
Split of county variation into smooth and unstructured parts & No & Posterior of the BYM2 mixing parameter was $86\%$ to $95\%$ as wide as its prior at both sample sizes (Study 1). \\
Scales $\tau_m$, $\sigma_\ell$ & Partly & Coverage $0.80$ to $1.00$ but wide intervals and mild overestimation (Studies 4 and 5). \\
Spatial autocorrelation (Moran's $I$) of the evacuation field & Partly & Basis intervals too narrow (coverage $0.46$, basis truth). ICAR intervals better (coverage $0.82$, ICAR truth) (Study 5). \\
County effect maps $\D_{\cdot\ell}$ & Partly & Correlation with truth $0.64$ to $0.78$ for TP and PAP and about $0.4$ for SP, whose true departures were about half as large (Studies 4 and 5). On the first field drawn the SP map was not recovered, but it was on redrawn fields (Study 3). Recovery depends on the realized variation of the county field. \\
Covariate effects $\bfbeta_z$, $\bfxi_\ell$ & Yes, if no confounder is omitted & Leaving out varying effects biased $\beta_z$ by about $40\%$ (Study 5). An omitted county covariate biased $\beta_z$ and $\bfxi_\ell$ through its respondent weighted correlation with $\Z$ (Study 6). \\
\bottomrule
\end{tabular}
\end{table}

\subsection{Results from the simulation}
\label{sec:simresults}

Since respondent selection in the simulation depends only on $\bfx_i$, models that condition on $\bfx_i$ behave as they should and recover the average effects of trust, protective action and information with small bias and near nominal coverage. Weighting the likelihood instead gives coverage of about $0.5$ for these effects. The weights vary substantially by individual, so the weighted likelihood behaves as if it had more information than it has, and its intervals are too narrow. The weighting also lets a few heavily weighted respondents dominate their counties, which makes the county map much less accurate, with a correlation of $0.38$ with the true evacuation field against $0.68$ to $0.71$ for the conditioned models. At $n = 1300$ the models that do and do not condition on $\bfx_i$ are difficult to distinguish because all intervals are wide, but at $n = 5000$ the intervals shrink and the models without $\bfx_i$ show about twice the bias of those with it.

Increasing the sample size helps the average effects, but it does much less for the quantities that describe county variation. The clearest example comes from Study 1, where the evacuation intercept had the BYM2 prior of \citet{riebler2016}. This prior models the spatial field as $\tau(\sqrt{\rho}\,\bm u + \sqrt{1-\rho}\,\bm e)$, where $\bm u$ is a scaled ICAR field and $\bm e$ has independent standard normal entries, so the mixing parameter $\rho \in [0,1]$ splits county variation into a smooth part and an unstructured part. Its posterior is almost as wide as its prior at both sample sizes, so quadrupling the number of respondents tells us almost nothing new about how county variation is split. The data therefore carry little information about how the county variation is split between its spatially structured part and its unstructured part, and more respondents in the same counties do not add it. In the later studies, which dropped the split and represented the evacuation intercept by a single smooth field, the correlation between the estimated and true evacuation fields was about $0.79$, against $0.62$ to $0.75$ in Study 2, where the split was kept (Supplement, Sections S5 and S7).

The recovery of the county varying effects depends mostly on how large the true departures are compared with the noise in each county. In the first field we drew, the departures for trust were about half as large as those for the other factors, and the trust map was not recovered at all. On new draws of the field, and when the field was made larger by doubling or tripling its scale, the trust map was recovered about as well as the others, so the failure came from the realized variation of the trust fields, and this was nothing specific to trust. In Studies 4 and 5, where the true trust departures were again about half as large as the others, the correlation between the estimated and true trust maps was about $0.4$, against $0.64$ to $0.78$ for the other two factors. Further, explaining part of the departures by a county covariate, as in (\ref{eq:slopecov}), lets counties with few respondents borrow information from counties with similar covariate values. This raised the correlation between the estimated and true county effects of threat perception from $0.51$ to $0.78$, and the coverage of their intervals in the most extreme counties from $0.47$ to $0.75$.

Leaving out county varying effects that do exist also harms the rest of the model. When the true effects vary but the model forces a common effect, the variation has to go somewhere else. Part of it moves into the county covariate effect $\beta_z$, which is biased by about $40\%$ of its own value, and part moves into the evacuation intercept field, whose scale is overestimated ($0.52$ against $0.46$ for the model with varying effects and a truth of $0.38$, under the basis truth of Study 5). Since the model also ignores a source of variation, the intervals for $b_\SP$ and $b_\PAP$ are $15\%$ to $20\%$ narrower than under the model with varying effects and their coverage falls to between $0.70$ and $0.78$. Including varying effects is therefore a safer default, even when the data cannot map them precisely.

A related problem arises when a county covariate is left out. We left out a covariate built from the Social Vulnerability Index and found that the bias in $\beta_z$ and $\bfxi_\ell$ followed the regression of the omitted covariate on $\Z$ weighted by the number of respondents in each county, not the ordinary correlation across counties. The model weighs counties by how many respondents they have, and the sample is concentrated in a few metropolitan counties. A covariate built to be uncorrelated with vehicle access across counties therefore had a respondent weighted slope of $-0.33$ and halved the estimated vehicle effect. The average effects of the latent factors changed little, because they are driven by differences between respondents rather than between counties. This result is why the analysis of the real data includes both county covariates, and it shows that the risk of confounding from an omitted county variable should be judged from respondent weighted relations.

The correlation between the latent factors also matters. All models in Studies 1 to 6 assumed $\R = \I_3$, while the truth had residual correlations of $0.34$, $0.45$ and $0.25$. Threat perception and protective action readiness share variation, so when the model treats them as independent, part of the effect of readiness on evacuation is credited to threat perception. As a result, $b_\TP$ was overestimated by about its own value under every spatial prior. Study 7 fits the same samples with $\R$ estimated. The bias in $b_\TP$ falls from $0.095$ to $0.001$ under the basis and from $0.126$ to $0.037$ under ICAR, and the coverage of its intervals rises from $0.52$ to $0.88$ and from $0.34$ to $0.84$. The residual correlations themselves are recovered with coverage between $0.85$ and $0.94$. The other average effects change little, so the model for the real data estimates $\R$.

Finally, these conclusions do not depend on the choice of spatial prior. The Moran basis and the scaled ICAR prior give the same conclusions about average effects, covariate effects and county maps. They differ in two details. Each prior was scored against a truth generated from the same prior, so the two truths differ. ICAR recovered the scale of the evacuation field of its own truth almost exactly ($0.244$ against $0.245$), while the basis overestimated the scale of its truth by about $20\%$ ($0.46$ against $0.38$), and ICAR gave honest intervals for Moran's $I$, with coverage $0.82$ against $0.46$ under the basis. The basis restricts every field to the $11$ smoothest patterns, so every field it produces has strong spatial autocorrelation with overconfident intervals. The basis, in turn, was able to recover a slightly better evacuation map in the most extreme counties.

These findings guide how we present and interpret the real-data results. As average effects are recovered with reasonable accuracy, we report their estimates along with their credible intervals. In contrast, the partial recovery of county rankings and the shrinkage of county-level effects suggest that spatial results are better presented as exceedance probabilities rather than point estimates. Similarly, because the scales of the county-level fields and Moran's $I$ are less reliably recovered, we interpret them as approximate indicators of spatial variation and dependence rather than precise quantities.

\section{Results for Hurricane Helene}
\label{sec:results}

We now turn to the subject-matter questions that motivated this study. Specifically, we examine the factors associated with evacuation during Hurricane Helene, how individuals perceived the threat, trusted warnings, and prepared for protective action, and whether the factors associated with evacuation varied across counties. To address these questions, we estimate three versions of the model that differ only in their spatial part. The main model uses the Moran basis with county varying effects. The second sets the varying effects to zero, $\D = \bm 0$, so that every county shares the same effects, and the third replaces the basis by the scaled ICAR prior. All three use the full design matrix, both county covariates, correlated factors and the measurement model of Section~\ref{sec:meas} with targeted cross-loadings and a method factor. To check that the measurement model does not drive conclusions, we also fit each version with a standard measurement model in which every item measures only its own factors. In Equation~\ref{eq:grm}, the standard model sets all cross-loadings $\chi_{j\ell'}$ and the method factor loading $\delta$ to zero. The targeted model used for the main results frees three cross-loadings, those of the two area-based threat perception items and the gas tank item on trust, and the method factor loading of the two near duplicate trust items.

\subsection{Model checking}
\label{sec:checks}

For all six fits no lack of convergence was detected. There were no divergent transitions, the energy diagnostic was at least $0.46$, the largest $\Rhat$ over all parameters was $1.020$ and the smallest bulk effective sample size was $208$. For the three main fits the largest $\Rhat$ was $1.012$.

The posterior predictive checks pointed to the measurement model as the main source of misfit, and this check guided the choice of the main model. For each pair of items we compared the observed rank correlation with its posterior predictive distribution, as a standard check of whether an item response model captures the dependence between items \citep{levy2009,gabry2019}. If the model fitted perfectly, about $10\%$ of pairs, or about $3$ of the $31$ pairs within a factor and $7$ of the $74$ pairs across factors, would fall outside the $90\%$ predictive interval. Under the standard measurement model, $16$ pairs within a factor and $42$ pairs across factors fell outside. The misfit followed the wording of the questions. The first two trust items, which ask whether the respondent trusted the forecasts and the emergency information when they were issued, are almost the same question and were more correlated than a single factor allows. Two threat perception items ask about the risk to the respondent's area rather than to themselves, and one protective action item asks whether they filled their car's gas tank, a small step that people take when they believe a forecast. All three were more strongly related to the trust items than the standard model allowed. The targeted model lets these three items load on trust as well and adds a method factor for the two near duplicate trust items. A version that let every item load on every factor did not converge, because the threat perception and protective action factors could trade places (Supplement, Section S11).

The three cross-loadings are clearly nonzero, with posterior means of $0.48$ and $0.52$ for the two area-based threat perception items and $0.44$ for the gas tank item, all with $90\%$ intervals far from zero. The last is about half the magnitude of that item's loading on its own factor, so filling the gas tank reflects trust in the warnings as well as general readiness, with about half the weight. The common method factor loading is $1.39$, with interval $(1.17, 1.61)$. With these additions the number of item pairs outside the predictive interval fell to $10$ within factors and $27$ across factors, and the mean absolute gap between observed and predicted correlations fell by about a third. Some misfit remains, which we return to in Section~\ref{sec:discussion}. The simulations could not have revealed this problem, because their data were generated from the model's own measurement assumptions.

\subsection{What drives evacuation}
\label{sec:effects}

Table~\ref{tab:effects} gives the average effects. Since each latent factor has residual standard deviation one, $b_\ell$ is the change in the log odds of reporting a higher evacuation category for a one residual standard deviation increase in factor $\ell$, holding the other factors, the covariates and the county fixed. A residual standard deviation is the spread of the factor among respondents with the same information, demographics and county, and is smaller than the spread of the factor in the whole sample. The same unit is used for the effects on the factors in Section~\ref{sec:demog}.

Protective action readiness has by far the largest effect. In the main model $b_\PAP = 1.26$, with $90\%$ interval $(1.02, 1.50)$. A respondent who is one residual standard deviation higher in readiness, for example one who had an evacuation plan, checked their supplies and warned family members, had about $3.5$ times the odds of reporting more evacuation. Information received also raised evacuation directly, with $b_{\IR} = 0.51$, interval $(0.30, 0.72)$, so one standard deviation more warning information multiplied the odds by about $1.7$ over and above its effect through the factors.

Trust in warnings has a clear negative effect.
The estimate is $b_\SP = -0.74$, with interval
$(-0.94, -0.55)$. Among respondents with the same threat perception and readiness, those who trusted the forecasts and emergency information more were less likely to evacuate, with about half the odds for each residual standard deviation of trust. This is a conditional effect, and it should not be read as saying that trust in warnings discourages protective action. Trust is positively related to readiness, both through the residual correlation of $0.22$ and because information raises both factors. Once readiness is held fixed, the remaining variation in trust may reflect confidence that the official information was adequate for the respondent's own situation. In western North Carolina, evacuation orders were issued in some counties, often only for people near particular dams and rivers, and not at all in others \citep{hawes2025}. If the guidance that respondents trusted did not call for leaving their location, trusting it would favor staying, and in an inland flood many protective actions, such as moving to higher floors or staying off flooded roads, do not involve leaving. The survey cannot separate these explanations, but the result shows that trust and readiness play different roles and should not be combined into a single score of preparedness.

The effect of threat perception is small and uncertain. The estimate is $b_\TP = 0.09$, with interval $(-0.11, 0.29)$. This does not mean that threat perception is irrelevant. It means that, once readiness and trust are known, knowing how threatened a respondent felt adds little. Threat perception and readiness are moderately correlated, with a residual correlation of $0.42$, and our simulation showed that a model which ignores this correlation would credit part of the effect of readiness to threat perception (Section~\ref{sec:simresults}).

Information received raises all three factors, most strongly protective action readiness ($a_\PAP = 1.14$), followed by threat perception ($a_\TP = 0.59$) and trust ($a_\SP = 0.38$). Combining these paths with the effects on evacuation shows how information was utilized. Multiplying posterior means, the path through readiness ($1.14 \times 1.26 \approx 1.44$) is almost three times the direct effect of information ($0.51$), the path through trust is negative ($0.38 \times (-0.74) \approx -0.28$) and the path through threat perception is negligible. Warning information therefore seems to have raised evacuation mainly by prompting people to prepare, rather than by raising their sense of threat.

The county covariates have no clear effect on the county level of evacuation. The share of households without a vehicle has $\beta_z = -0.11$, interval $(-0.30, 0.09)$, and the Social Vulnerability Index has $\beta_z = 0.07$, interval $(-0.18, 0.31)$. With $48$ counties and most respondents in a few of them, these intervals are wide, and the data cannot rule out moderate effects in either direction.

The average effects are similar across the three spatial versions and under the standard measurement model (Table~\ref{tab:effects}). Across the spatial versions, the effects of the three factors and of information move by at most $0.07$, well within one posterior standard deviation, and keep their signs and their conclusions about zero. The two county covariate effects, whose intervals all include zero, move by up to $0.11$, and the effect of social vulnerability changes sign. Between the two measurement models, the largest change is in $b_\SP$, which moves from $-0.80$ under the standard measurement model to $-0.74$, about half a posterior standard deviation. The one parameter that changes clearly is the residual correlation between threat perception and trust, which falls from $0.34$ to $0.26$, as expected, because the new cross-loadings now carry part of what the two factors share.

\begin{table}[tb]
\caption{\parbox[t]{\linewidth}{\raggedright\strut Average effects on evacuation and on the latent factors, with posterior means and $90\%$ credible intervals. The effects $b_\TP$, $b_\SP$ and $b_\PAP$ of threat perception, trust in warnings and protective action readiness, and the effect $b_{\IR}$ of information received are on the log odds of reporting more evacuation. The paths $a_\TP$, $a_\SP$ and $a_\PAP$ are the effects of information received on the three factors. The effects $\beta_z$ of the share of households without a vehicle and of the Social Vulnerability Index are on the county level of evacuation. $R_{\ell,\ell'}$ is the residual correlation between factors $\ell$ and $\ell'$. The first three columns use the targeted measurement model and differ in their spatial part. The last column refits the main model with the standard measurement model.\strut}}
\label{tab:effects}
\centering
\scriptsize
\begin{adjustbox}{max width=\linewidth}
\begin{tabular}{lcccc}
\toprule
& \multicolumn{3}{c}{Targeted measurement} & Standard measurement \\
\cmidrule(lr){2-4}\cmidrule(lr){5-5}
Parameter & Basis, varying & Basis, common & ICAR, varying & Basis, varying \\
\midrule
$b_\TP$ & $0.09$ $(-0.11, 0.29)$ & $0.15$ $(-0.03, 0.33)$ & $0.12$ $(-0.08, 0.32)$ & $0.11$ $(-0.10, 0.32)$ \\
$b_\SP$ & $-0.74$ $(-0.94, -0.55)$ & $-0.67$ $(-0.85, -0.50)$ & $-0.74$ $(-0.94, -0.54)$ & $-0.80$ $(-1.01, -0.60)$ \\
$b_\PAP$ & $1.26$ $(1.02, 1.50)$ & $1.20$ $(0.99, 1.42)$ & $1.24$ $(1.01, 1.48)$ & $1.26$ $(1.02, 1.51)$ \\
$b_{\IR}$ & $0.51$ $(0.30, 0.72)$ & $0.51$ $(0.31, 0.71)$ & $0.52$ $(0.32, 0.72)$ & $0.52$ $(0.31, 0.72)$ \\
$a_\TP$ & $0.59$ $(0.54, 0.65)$ & $0.59$ $(0.54, 0.65)$ & $0.59$ $(0.53, 0.65)$ & $0.61$ $(0.55, 0.67)$ \\
$a_\SP$ & $0.38$ $(0.32, 0.43)$ & $0.38$ $(0.32, 0.43)$ & $0.38$ $(0.32, 0.44)$ & $0.38$ $(0.32, 0.43)$ \\
$a_\PAP$ & $1.14$ $(1.07, 1.22)$ & $1.14$ $(1.07, 1.21)$ & $1.14$ $(1.07, 1.21)$ & $1.14$ $(1.07, 1.22)$ \\
$\beta_{z}$, no vehicle & $-0.11$ $(-0.30, 0.09)$ & $-0.08$ $(-0.23, 0.07)$ & $-0.10$ $(-0.33, 0.12)$ & $-0.11$ $(-0.30, 0.09)$ \\
$\beta_{z}$, SVI & $0.07$ $(-0.18, 0.31)$ & $-0.03$ $(-0.22, 0.16)$ & $0.08$ $(-0.20, 0.34)$ & $0.07$ $(-0.17, 0.32)$ \\
$R_{\TP,\SP}$ & $0.26$ $(0.21, 0.31)$ & $0.26$ $(0.21, 0.32)$ & $0.26$ $(0.21, 0.31)$ & $0.34$ $(0.29, 0.39)$ \\
$R_{\TP,\PAP}$ & $0.42$ $(0.37, 0.47)$ & $0.42$ $(0.37, 0.47)$ & $0.42$ $(0.37, 0.47)$ & $0.43$ $(0.38, 0.48)$ \\
$R_{\SP,\PAP}$ & $0.22$ $(0.17, 0.28)$ & $0.22$ $(0.17, 0.27)$ & $0.22$ $(0.17, 0.28)$ & $0.25$ $(0.20, 0.30)$ \\
\bottomrule
\end{tabular}
\end{adjustbox}
\end{table}

\subsection{Who perceives, trusts and acts}
\label{sec:demog}

The demographic effects show which groups are harder to reach. Trust in warnings rises steadily with age, education and income. Respondents aged $55$ and over have trust about $0.6$ to $0.7$ standard deviations higher than those aged $18$ to $24$, respondents with a bachelor's degree or higher about $0.4$ to $0.5$ higher than those with a high school education or less, and respondents with incomes above \$150{,}000 about $0.7$ higher than those below \$10{,}000. Young, less educated and lower income residents are therefore the groups least likely to trust forecasts and emergency information. Threat perception is lower among Black respondents, by $0.20$ standard deviations with interval $(-0.39, -0.03)$, among respondents aged $75$ and over, by $0.38$, and in Tennessee, by $0.21$, and differs little across the other groups. The lower threat perception of the oldest residents is notable, since older adults are often among the most vulnerable in hurricanes. About half of the deaths from Hurricane Katrina in Louisiana were of people aged $75$ and over \citep{brunkard2008}. Protective action readiness is higher for ages $25$ to $34$ and $55$ to $64$ and for incomes above \$100{,}000, and lower in Georgia and Tennessee than in North Carolina.

Given the three factors, respondents aged $35$ to $74$ were less likely to evacuate than those aged $18$ to $24$, with effects between $-0.6$ and $-0.9$ on the log odds scale. Respondents aged $55$ and over were thus more trusting and, in some age groups, better prepared, while those aged $35$ to $74$ were less likely to leave once these factors are accounted for, which may reflect attachment to home or practical difficulty in leaving. None of the interactions with sex has an interval that excludes zero. The full table is in Section S11 of the Supplement.

\subsection{Do the drivers of evacuation differ across counties?}
\label{sec:county}

We find limited evidence that the drivers of evacuation differed across counties. The scales of the county intercept fields range from $0.10$ to $0.21$ for the three latent factors, while the evacuation intercept has a scale of $0.38$ with a wide interval $(0.04, 0.83)$. The varying-effect scales are $0.30$ for threat perception, $0.11$ for trust and $0.25$ for protective action, with intervals extending close to zero. Neither vehicle access nor social vulnerability clearly explains this variation. The largest effect is that of social vulnerability on the trust effect, $0.14$ $(-0.06, 0.34)$.

\begin{figure}[tb]
\centering
\includegraphics[width=\linewidth]{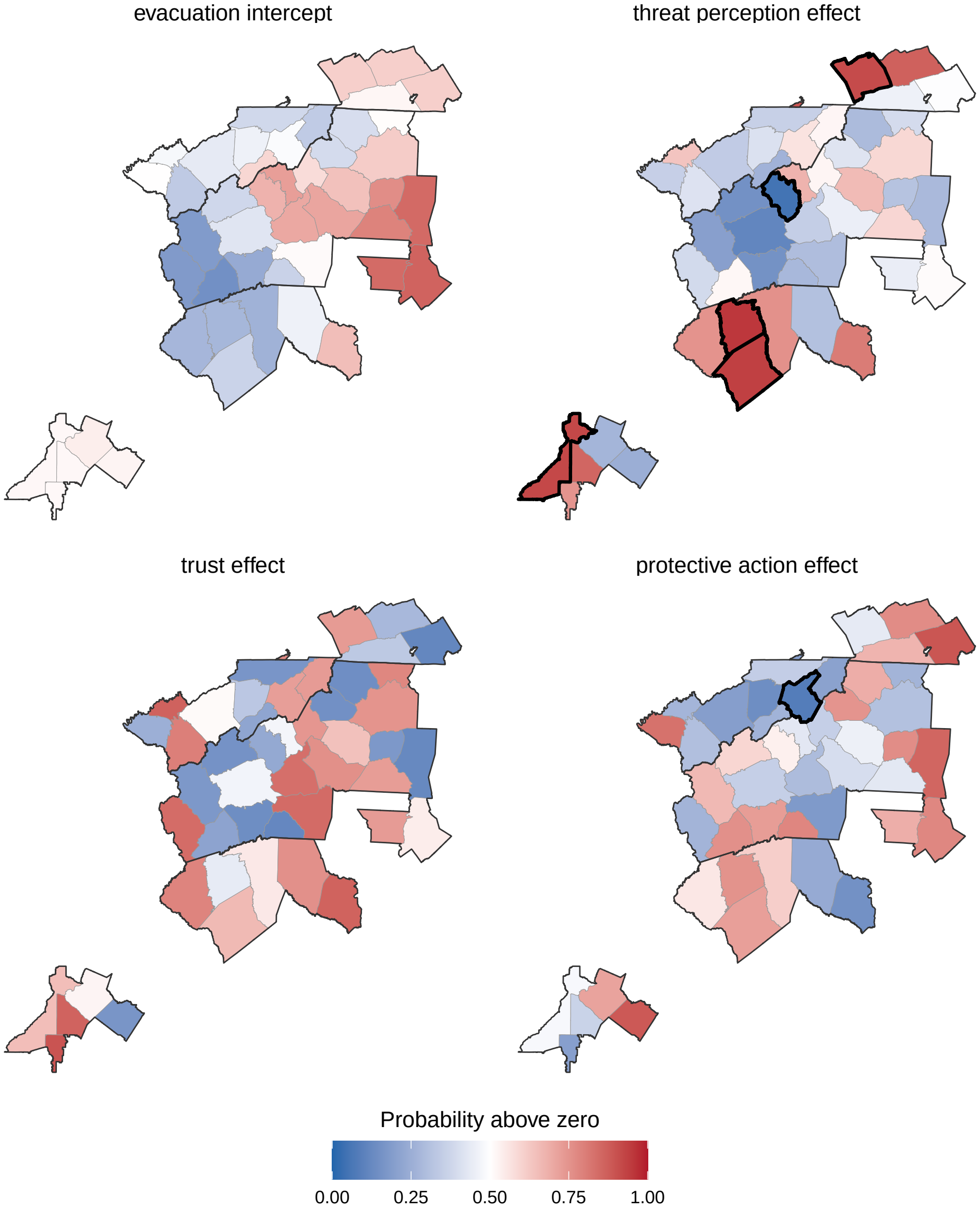}
\caption{Posterior probability that each county value is above zero, for the evacuation intercept $\phi_c$ and county departures in the three factor effects, $D_{c\ell}$. Red indicates values more likely above the average and blue below it. Outlined counties have probabilities above $0.9$ or below $0.1$.}
\label{fig:exceed}
\end{figure}

Given the limited recovery of county effects in the simulations, we present exceedance probabilities, $\Pr(\phi_c > 0 \mid \text{data})$ and $\Pr(D_{c\ell} > 0 \mid \text{data})$, rather than point estimates (Figure~\ref{fig:exceed}). We use probabilities above $0.9$ or below $0.1$ to identify stronger evidence of departures from the average, and also examine a less stringent threshold, above $0.8$ or below $0.2$, following the decision rule that \citet{richardson2004} calibrated for spatially smoothed estimates. These are county-specific probabilities, and whether a county belongs to a cluster is assessed separately below.

At the $0.9$ threshold, only $6$ of the $192$ values in the four displayed maps are flagged. Five involve the threat perception effect, which is stronger in Fulton County, Georgia, Anderson and Pickens Counties, South Carolina, and Smyth County, Virginia, but weaker in Yancey County, North Carolina. The sixth indicates a weaker protective action effect in Carter County, Tennessee. No county shows a clear departure in evacuation level. These findings are sensitive to measurement specification, that is, under the standard measurement model, no county is flagged for threat perception and two are flagged for protective action. In the additional trust intercept map, higher trust is indicated in Hamblen and Jefferson Counties, Tennessee, and lower trust in McDowell and Mitchell Counties, North Carolina.

At the $0.8$ threshold, $63$ of the $336$ values across all seven county fields are flagged, revealing broader regional patterns. Western North Carolina tends towards lower trust, lower evacuation and a weaker threat perception effect, while the Charlotte area shows higher evacuation and East Tennessee higher trust. Stronger threat perception effects appear around metropolitan Atlanta, Upstate South Carolina and southwest Virginia. A separate local Moran test of the evacuation intercept field, applied at every posterior draw and compared with draws from the prior, finds no reliable local clusters. No county has a posterior cluster probability above $0.58$. The Charlotte area leans towards higher evacuation and western North Carolina and Upstate South Carolina towards lower, but only two to three times as often as under the prior alone. The global Moran's $I$ of $\bfphi$ has the same posterior as prior distribution, so the survey carries almost no information about the overall spatial autocorrelation of evacuation (see Supplement, Section S11).

However, these patterns remain completely exploratory. Spatial smoothing encourages neighboring counties to be similar, and the counties flagged at stricter thresholds change with the measurement model. Moreover, our simulations showed only partial recovery of county maps, with correlations of approximately $0.4$ to $0.8$ and substantial shrinkage at the observed sample size of $48$ counties and a median of $12$ respondents per county. Thus, the lack of strong county-level evidence does not imply that evacuation drivers were uniform across counties. Rather, the county differences in the Helene data appear to be small, and the simulation already showed that county differences of this small magnitude are harder to recover than the larger ones.

\subsection{Model comparison}
\label{sec:compare}

Table~\ref{tab:loo} compares the three versions by approximate leave one out cross validation \citep{vehtari2017}. The differences are about one standard error, so the data cannot tell the versions apart. The version with common effects has the highest expected log predictive density (ELPD), and the versions with varying effects are within $3.5$ points, with standard errors of about $3.3$. The Pareto $k$ diagnostic exceeded $0.7$ for at most $0.1\%$ of respondents in any version, with a largest value of $0.82$, so the approximation is reliable for almost all respondents. We keep the model with varying effects as the main model because it answers the substantive question directly, shows no clear loss in predictive accuracy, and the simulation showed that forcing common effects when the effects do vary biases the county covariate effects and inflates the evacuation field.

\begin{table}[tb]
\caption{\parbox[t]{\linewidth}{\raggedright\strut Approximate leave one out cross validation for the three versions with the targeted measurement model. Here, higher ELPD is better, and the effective number of parameters measures model complexity. Differences are relative to the best version.\strut}}
\label{tab:loo}
\centering
\small
\begin{tabular}{lcccc}
\toprule
Model & ELPD difference & SE of difference & ELPD & Effective parameters \\
\midrule
Basis, common effects & $0.0$ & & $-907.5$ & $108.0$ \\
ICAR, varying effects & $-3.4$ & $3.4$ & $-910.9$ & $132.6$ \\
Basis, varying effects & $-3.5$ & $3.2$ & $-911.0$ & $130.7$ \\
\bottomrule
\end{tabular}
\end{table}

\section{Discussion}
\label{sec:discussion}

This study asked what drove evacuation during Hurricane Helene and whether the drivers differed from county to county. Readiness to take protective action was the strongest driver of evacuation, and warning information raised evacuation both directly and, above all, by prompting people to prepare. Trust in warnings had a clear negative effect once threat perception and readiness were held fixed, and threat perception added little once the other two factors were known. These results are consistent with the PADM framework \citep{lindell2012}, which gives a central role to warnings and other information and to people's perceptions of the protective actions available to them, but they also show that the three factors play different roles and should not be combined into a single preparedness score. For emergency managers, the results suggest that warning messages are most effective when they help people prepare, for example by prompting them to make an evacuation plan, check supplies and warn others, rather than only by stressing the severity of the threat. The negative conditional effect of trust deserves further study. One possible interpretation is that people who trusted the official information followed guidance that, in many inland places, did not call for leaving \citep{hawes2025}. If so, the content of the guidance matters as much as whether people trust it.

The demographic results point to groups that are harder to reach. Young, less educated and lower income residents trusted warnings least, and residents aged $75$ and over perceived the threat as lower than younger adults. Residents aged $35$ to $74$ were also less likely to evacuate once their trust and readiness were taken into account. Inland flooding in Southern Appalachia struck many rural communities \citep{first2026}, and older adults are among the most vulnerable in hurricanes \citep{brunkard2008}, so these gaps matter for how warnings are designed and delivered in similar events.

The data show little evidence that the drivers of evacuation differed across counties, and no county stands out as having unusually low evacuation. Our simulation shows how this result should be interpreted. A survey with $48$ counties and a median of $12$ respondents per county can recover average effects well, but it can recover county effects only partly. Quantities that describe county variation, such as the split of variation into smooth and unstructured parts, the standard deviation across the county fields and their spatial autocorrelation, are recovered well only when the county differences are large compared with the noise in each county, and adding respondents to the counties did not help in that respect. The absence of clear county differences in the Helene data is therefore a statement about what the survey can detect, not evidence that every county was alike. Surveys designed to study local differences in evacuation should therefore check whether county differences of plausible magnitude can be detected with the planned design.

Two methodological lessons apply beyond this study. The first concerns the sampling design. Conditioning on the variables used to build the weights recovered the average effects in the simulation, while weighting the likelihood gave intervals that were far too narrow and county maps that were much less accurate. This agrees with earlier arguments for model based survey inference \citep{little2004,gelman2007}. It holds when selection depends on the conditioning variables, which is the assumption behind raking the weights to those variables in the first place. The second concerns measurement. The largest source of misfit in the real data was the measurement model, which a simulation generated from the model's own assumptions could not reveal. Targeted cross-loadings and a method factor, chosen from the wording of the items, reduced the misfit by about a third. They left the average effects almost unchanged, with the largest change, in the effect of trust, about half a posterior standard deviation. Letting every item load freely on every factor did not converge. \citet{muthen2012} instead give all cross-loadings small-variance priors, and \citet{asparouhov2015} discuss the choice of prior variance and of model selection tools when many cross-loadings are estimated. In applications such as ours, posterior predictive checks of item correlations are a simple way to find where the measurement model fails, and the item wording is a good guide to how to mitigate it.

The study has certain limitations. First, the data are cross-sectional, and evacuation behavior was self-reported after the event. As a result, the estimated effects represent associations rather than causal relationships and may be affected by recall bias. The evacuation measure also introduces some ambiguity because respondents were asked how much they evacuated, making intermediate responses, such as “a little,” difficult to interpret. Second, although conditioning on the survey design variables helps account for sample selection, this adjustment is sufficient only if selection depends on the observed variables. Respondents who participated in an online panel after the disaster may differ from those who did not in ways that the survey weights cannot capture. For example, residents in the hardest-hit areas may have been unable to respond because of power or internet outages \citep{first2026}, potentially reducing the representation of those most exposed to the disaster.

Additional limitations concern the spatial model and measurement structure. Unmeasured county-level factors, such as local flood severity, may confound the estimated effects of county-level covariates. Our simulation results suggest that the resulting bias depends on the respondent-weighted relationship between the omitted and included covariates. Some measurement misfit also remains despite the inclusion of targeted cross-loadings. Furthermore, the spatial estimates depend on modeling choices, including the rank of the Moran basis and the addition of an edge connecting the Atlanta-area counties to the rest of the map. However, the scaled ICAR prior, which does not require a rank choice, produced similar conclusions, providing some reassurance about the robustness of the spatial findings.

These limitations also point to several directions for future research. Linking survey responses to location-specific measures of flood exposure, such as observed flood extent or rainfall, would help distinguish differences in actual exposure from differences in protective behavior. Incorporating information on where evacuation orders were issued could also help assess possible explanations for the negative association between trust in warnings and evacuation. Finally, combining surveys across multiple disaster events or designing surveys with broader geographic coverage would provide more information for estimating county-level variation, which remains difficult to recover from a single survey with the current design.

\begin{acks}[Acknowledgments]
This article is released to inform interested parties of ongoing research and to encourage discussion. The views expressed on statistical issues are those of the authors and not those of the NSF. 
\end{acks}

\begin{funding}
This research was partially supported by the U.S. National Science Foundation (NSF) under NCSE-2215168 and DMS-2610253.
\end{funding}

\section*{Statement on AI use}
Generative AI tools were used to assist with language editing to improve clarity, and code development. The authors take full responsibility for the content of the manuscript.

\bibliographystyle{spr-ims-nameyear}
\bibliography{helene_aoas_main.bib}

@article{wikle1998hierarchical,
  title={Hierarchical Bayesian space-time models},
  author={Wikle, Christopher K and Berliner, L Mark and Cressie, Noel},
  journal={Environmental and ecological statistics},
  volume={5},
  number={2},
  pages={117--154},
  year={1998},
  publisher={Springer}
}

@techreport{hagen2025helene,
  author      = {Hagen, Andrew B. and Cangialosi, John P. and Chenard, Marc and Alaka, Laura and Delgado, Sandy},
  title       = {Tropical Cyclone Report: {H}urricane {H}elene ({AL092024}), 24--27 {S}eptember 2024},
  institution = {National Hurricane Center},
  year        = {2025},
  note        = {Updated 17 February 2026},
  url         = {https://www.nhc.noaa.gov/data/tcr/AL092024_Helene.pdf}
}

@article{lindell2012,
  author  = {Lindell, Michael K. and Perry, Ronald W.},
  title   = {The protective action decision model: Theoretical modifications and additional evidence},
  journal = {Risk Analysis},
  year    = {2012},
  volume  = {32},
  number  = {4},
  pages   = {616--632},
  doi     = {10.1111/j.1539-6924.2011.01647.x}
}

@article{huang2016,
  author  = {Huang, Shih-Kai and Lindell, Michael K. and Prater, Carla S.},
  title   = {Who leaves and who stays? {A} review and statistical meta-analysis of hurricane evacuation studies},
  journal = {Environment and Behavior},
  year    = {2016},
  volume  = {48},
  number  = {8},
  pages   = {991--1029},
  doi     = {10.1177/0013916515578485}
}

@article{thompson2017,
  author  = {Thompson, Rebecca R. and Garfin, Dana Rose and Silver, Roxane Cohen},
  title   = {Evacuation from natural disasters: A systematic review of the literature},
  journal = {Risk Analysis},
  year    = {2017},
  volume  = {37},
  number  = {4},
  pages   = {812--839},
  doi     = {10.1111/risa.12654}
}

@article{pfeffermann1993,
  author  = {Pfeffermann, Danny},
  title   = {The role of sampling weights when modeling survey data},
  journal = {International Statistical Review},
  year    = {1993},
  volume  = {61},
  number  = {2},
  pages   = {317--337},
  doi     = {10.2307/1403631}
}

@article{gelman2007,
  author  = {Gelman, Andrew},
  title   = {Struggles with survey weighting and regression modeling},
  journal = {Statistical Science},
  year    = {2007},
  volume  = {22},
  number  = {2},
  pages   = {153--164},
  doi     = {10.1214/088342306000000691}
}

@article{little2004,
  author  = {Little, Roderick J.},
  title   = {To model or not to model? {C}ompeting modes of inference for finite population sampling},
  journal = {Journal of the American Statistical Association},
  year    = {2004},
  volume  = {99},
  number  = {466},
  pages   = {546--556},
  doi     = {10.1198/016214504000000467}
}

@article{gelmanlittle1997,
  author  = {Gelman, Andrew and Little, Thomas C.},
  title   = {Poststratification into many categories using hierarchical logistic regression},
  journal = {Survey Methodology},
  year    = {1997},
  volume  = {23},
  number  = {2},
  pages   = {127--135}
}

@article{savitsky2016,
  author  = {Savitsky, Terrance D. and Toth, Daniell},
  title   = {Bayesian estimation under informative sampling},
  journal = {Electronic Journal of Statistics},
  year    = {2016},
  volume  = {10},
  number  = {1},
  pages   = {1677--1708},
  doi     = {10.1214/16-EJS1153}
}

@article{parker2023,
  author  = {Parker, Paul A. and Janicki, Ryan and Holan, Scott H.},
  title   = {Comparison of unit-level small area estimation modeling approaches for survey data under informative sampling},
  journal = {Journal of Survey Statistics and Methodology},
  year    = {2023},
  volume  = {11},
  number  = {4},
  pages   = {858--872},
  doi     = {10.1093/jssam/smad022}
}

@article{kish1992,
  author  = {Kish, Leslie},
  title   = {Weighting for unequal {$P_i$}},
  journal = {Journal of Official Statistics},
  year    = {1992},
  volume  = {8},
  number  = {2},
  pages   = {183--200}
}

@article{samejima1969,
  author  = {Samejima, Fumiko},
  title   = {Estimation of latent ability using a response pattern of graded scores},
  journal = {Psychometrika Monograph Supplement},
  year    = {1969},
  volume  = {34},
  number  = {4, Pt. 2},
  note    = {Psychometric Monograph No. 17}
}

@article{muthen2012,
  author  = {Muth{\'e}n, Bengt and Asparouhov, Tihomir},
  title   = {Bayesian structural equation modeling: A more flexible representation of substantive theory},
  journal = {Psychological Methods},
  year    = {2012},
  volume  = {17},
  number  = {3},
  pages   = {313--335},
  doi     = {10.1037/a0026802}
}

@article{asparouhov2015,
  author  = {Asparouhov, Tihomir and Muth{\'e}n, Bengt and Morin, Alexandre J. S.},
  title   = {Bayesian structural equation modeling with cross-loadings and residual covariances: Comments on {S}tromeyer et al.},
  journal = {Journal of Management},
  year    = {2015},
  volume  = {41},
  number  = {6},
  pages   = {1561--1576},
  doi     = {10.1177/0149206315591075}
}

@article{podsakoff2003,
  author  = {Podsakoff, Philip M. and MacKenzie, Scott B. and Lee, Jeong-Yeon and Podsakoff, Nathan P.},
  title   = {Common method biases in behavioral research: A critical review of the literature and recommended remedies},
  journal = {Journal of Applied Psychology},
  year    = {2003},
  volume  = {88},
  number  = {5},
  pages   = {879--903},
  doi     = {10.1037/0021-9010.88.5.879}
}

@article{wangwall2003,
  author  = {Wang, Fujun and Wall, Melanie M.},
  title   = {Generalized common spatial factor model},
  journal = {Biostatistics},
  year    = {2003},
  volume  = {4},
  number  = {4},
  pages   = {569--582},
  doi     = {10.1093/biostatistics/4.4.569}
}

@article{liu2005,
  author  = {Liu, Xuan and Wall, Melanie M. and Hodges, James S.},
  title   = {Generalized spatial structural equation models},
  journal = {Biostatistics},
  year    = {2005},
  volume  = {6},
  number  = {4},
  pages   = {539--557},
  doi     = {10.1093/biostatistics/kxi026}
}

@article{besag1991,
  author  = {Besag, Julian and York, Jeremy and Molli{\'e}, Annie},
  title   = {Bayesian image restoration, with two applications in spatial statistics},
  journal = {Annals of the Institute of Statistical Mathematics},
  year    = {1991},
  volume  = {43},
  number  = {1},
  pages   = {1--20},
  doi     = {10.1007/BF00116466}
}

@article{sorbye2014,
  author  = {S{\o}rbye, Sigrunn Holbek and Rue, H{\aa}vard},
  title   = {Scaling intrinsic {G}aussian {M}arkov random field priors in spatial modelling},
  journal = {Spatial Statistics},
  year    = {2014},
  volume  = {8},
  pages   = {39--51},
  doi     = {10.1016/j.spasta.2013.06.004}
}

@article{riebler2016,
  author  = {Riebler, Andrea and S{\o}rbye, Sigrunn H. and Simpson, Daniel and Rue, H{\aa}vard},
  title   = {An intuitive {B}ayesian spatial model for disease mapping that accounts for scaling},
  journal = {Statistical Methods in Medical Research},
  year    = {2016},
  volume  = {25},
  number  = {4},
  pages   = {1145--1165},
  doi     = {10.1177/0962280216660421}
}

@article{moran1950,
  author  = {Moran, Patrick A. P.},
  title   = {Notes on continuous stochastic phenomena},
  journal = {Biometrika},
  year    = {1950},
  volume  = {37},
  number  = {1/2},
  pages   = {17--23},
  doi     = {10.2307/2332142}
}

@article{anselin1995,
  author  = {Anselin, Luc},
  title   = {Local indicators of spatial association---{LISA}},
  journal = {Geographical Analysis},
  year    = {1995},
  volume  = {27},
  number  = {2},
  pages   = {93--115},
  doi     = {10.1111/j.1538-4632.1995.tb00338.x}
}

@article{dray2006,
  author  = {Dray, St{\'e}phane and Legendre, Pierre and Peres-Neto, Pedro R.},
  title   = {Spatial modelling: A comprehensive framework for principal coordinate analysis of neighbour matrices ({PCNM})},
  journal = {Ecological Modelling},
  year    = {2006},
  volume  = {196},
  number  = {3--4},
  pages   = {483--493},
  doi     = {10.1016/j.ecolmodel.2006.02.015}
}

@article{hughes2013,
  author  = {Hughes, John and Haran, Murali},
  title   = {Dimension reduction and alleviation of confounding for spatial generalized linear mixed models},
  journal = {Journal of the Royal Statistical Society Series B: Statistical Methodology},
  year    = {2013},
  volume  = {75},
  number  = {1},
  pages   = {139--159},
  doi     = {10.1111/j.1467-9868.2012.01041.x}
}

@article{murakami2017,
  author  = {Murakami, Daisuke and Yoshida, Takahiro and Seya, Hajime and Griffith, Daniel A. and Yamagata, Yoshiki},
  title   = {A {M}oran coefficient-based mixed effects approach to investigate spatially varying relationships},
  journal = {Spatial Statistics},
  year    = {2017},
  volume  = {19},
  pages   = {68--89},
  doi     = {10.1016/j.spasta.2016.12.001}
}

@article{gelfand2003,
  author  = {Gelfand, Alan E. and Kim, Hyon-Jung and Sirmans, C. F. and Banerjee, Sudipto},
  title   = {Spatial modeling with spatially varying coefficient processes},
  journal = {Journal of the American Statistical Association},
  year    = {2003},
  volume  = {98},
  number  = {462},
  pages   = {387--396},
  doi     = {10.1198/016214503000170}
}

@article{reich2006,
  author  = {Reich, Brian J. and Hodges, James S. and Zadnik, Vesna},
  title   = {Effects of residual smoothing on the posterior of the fixed effects in disease-mapping models},
  journal = {Biometrics},
  year    = {2006},
  volume  = {62},
  number  = {4},
  pages   = {1197--1206},
  doi     = {10.1111/j.1541-0420.2006.00617.x}
}

@article{hodges2010,
  author  = {Hodges, James S. and Reich, Brian J.},
  title   = {Adding spatially-correlated errors can mess up the fixed effect you love},
  journal = {The American Statistician},
  year    = {2010},
  volume  = {64},
  number  = {4},
  pages   = {325--334},
  doi     = {10.1198/tast.2010.10052}
}

@article{paciorek2010,
  author  = {Paciorek, Christopher J.},
  title   = {The importance of scale for spatial-confounding bias and precision of spatial regression estimators},
  journal = {Statistical Science},
  year    = {2010},
  volume  = {25},
  number  = {1},
  pages   = {107--125},
  doi     = {10.1214/10-STS326}
}

@article{hanks2015,
  author  = {Hanks, Ephraim M. and Schliep, Erin M. and Hooten, Mevin B. and Hoeting, Jennifer A.},
  title   = {Restricted spatial regression in practice: Geostatistical models, confounding, and robustness under model misspecification},
  journal = {Environmetrics},
  year    = {2015},
  volume  = {26},
  number  = {4},
  pages   = {243--254},
  doi     = {10.1002/env.2331}
}

@article{khan2022,
  author  = {Khan, Kori and Calder, Catherine A.},
  title   = {Restricted spatial regression methods: Implications for inference},
  journal = {Journal of the American Statistical Association},
  year    = {2022},
  volume  = {117},
  number  = {537},
  pages   = {482--494},
  doi     = {10.1080/01621459.2020.1788949}
}

@article{lewandowski2009,
  author  = {Lewandowski, Daniel and Kurowicka, Dorota and Joe, Harry},
  title   = {Generating random correlation matrices based on vines and extended onion method},
  journal = {Journal of Multivariate Analysis},
  year    = {2009},
  volume  = {100},
  number  = {9},
  pages   = {1989--2001},
  doi     = {10.1016/j.jmva.2009.04.008}
}

@article{carpenter2017,
  author  = {Carpenter, Bob and Gelman, Andrew and Hoffman, Matthew D. and Lee, Daniel and Goodrich, Ben and Betancourt, Michael and Brubaker, Marcus and Guo, Jiqiang and Li, Peter and Riddell, Allen},
  title   = {Stan: A probabilistic programming language},
  journal = {Journal of Statistical Software},
  year    = {2017},
  volume  = {76},
  number  = {1},
  pages   = {1--32},
  doi     = {10.18637/jss.v076.i01}
}

@article{vehtari2017,
  author  = {Vehtari, Aki and Gelman, Andrew and Gabry, Jonah},
  title   = {Practical {B}ayesian model evaluation using leave-one-out cross-validation and {WAIC}},
  journal = {Statistics and Computing},
  year    = {2017},
  volume  = {27},
  number  = {5},
  pages   = {1413--1432},
  doi     = {10.1007/s11222-016-9696-4}
}

@article{vehtari2021,
  author  = {Vehtari, Aki and Gelman, Andrew and Simpson, Daniel and Carpenter, Bob and B{\"u}rkner, Paul-Christian},
  title   = {Rank-normalization, folding, and localization: An improved {$\widehat{R}$} for assessing convergence of {MCMC} (with discussion)},
  journal = {Bayesian Analysis},
  year    = {2021},
  volume  = {16},
  number  = {2},
  pages   = {667--718},
  doi     = {10.1214/20-BA1221}
}

@misc{betancourt2016,
  author       = {Betancourt, Michael},
  title        = {Diagnosing suboptimal cotangent disintegrations in {H}amiltonian {M}onte {C}arlo},
  year         = {2016},
  howpublished = {arXiv:1604.00695}
}

@article{gabry2019,
  author  = {Gabry, Jonah and Simpson, Daniel and Vehtari, Aki and Betancourt, Michael and Gelman, Andrew},
  title   = {Visualization in {B}ayesian workflow},
  journal = {Journal of the Royal Statistical Society Series A: Statistics in Society},
  year    = {2019},
  volume  = {182},
  number  = {2},
  pages   = {389--402},
  doi     = {10.1111/rssa.12378}
}

@misc{gelman2020workflow,
  author       = {Gelman, Andrew and Vehtari, Aki and Simpson, Daniel and Margossian, Charles C. and Carpenter, Bob and Yao, Yuling and Kennedy, Lauren and Gabry, Jonah and B{\"u}rkner, Paul-Christian and Modr{\'a}k, Martin},
  title        = {Bayesian workflow},
  year         = {2020},
  howpublished = {arXiv:2011.01808}
}

@article{morris2019,
  author  = {Morris, Tim P. and White, Ian R. and Crowther, Michael J.},
  title   = {Using simulation studies to evaluate statistical methods},
  journal = {Statistics in Medicine},
  year    = {2019},
  volume  = {38},
  number  = {11},
  pages   = {2074--2102},
  doi     = {10.1002/sim.8086}
}

@article{gneiting2007,
  author  = {Gneiting, Tilmann and Raftery, Adrian E.},
  title   = {Strictly proper scoring rules, prediction, and estimation},
  journal = {Journal of the American Statistical Association},
  year    = {2007},
  volume  = {102},
  number  = {477},
  pages   = {359--378},
  doi     = {10.1198/016214506000001437}
}

@article{flanagan2011,
  author  = {Flanagan, Barry E. and Gregory, Edward W. and Hallisey, Elaine J. and Heitgerd, Janet L. and Lewis, Brian},
  title   = {A social vulnerability index for disaster management},
  journal = {Journal of Homeland Security and Emergency Management},
  year    = {2011},
  volume  = {8},
  number  = {1},
  doi     = {10.2202/1547-7355.1792}
}

@misc{cdcsvi2022,
  author       = {{Centers for Disease Control and Prevention and Agency for Toxic Substances and Disease Registry}},
  title        = {{CDC/ATSDR} Social Vulnerability Index 2022 Database},
  year         = {2024},
  howpublished = {Geospatial Research, Analysis, and Services Program},
  url          = {https://www.atsdr.cdc.gov/place-health/media/pdfs/2024/10/SVI2022Documentation.pdf}
}

@article{first2026,
  author  = {First, Jennifer M. and Sunde, Michael and Waddle, Megan and Kintziger, Kristina and Ellis, Kelsey and Scales, Sarah and Fazio, Jordan and Houston, J. Brian},
  title   = {Flood exposure, health outcomes, and recovery needs following {H}urricane {H}elene in {S}outhern {A}ppalachia},
  journal = {Environmental Hazards},
  year    = {2026},
  note    = {Published online 18 February 2026},
  doi     = {10.1080/17477891.2026.2631993}
}

@article{cutter2003,
  author  = {Cutter, Susan L. and Boruff, Bryan J. and Shirley, W. Lynn},
  title   = {Social vulnerability to environmental hazards},
  journal = {Social Science Quarterly},
  year    = {2003},
  volume  = {84},
  number  = {2},
  pages   = {242--261},
  doi     = {10.1111/1540-6237.8402002}
}

@article{richardson2004,
  author  = {Richardson, Sylvia and Thomson, Andrew and Best, Nicky and Elliott, Paul},
  title   = {Interpreting posterior relative risk estimates in disease-mapping studies},
  journal = {Environmental Health Perspectives},
  year    = {2004},
  volume  = {112},
  number  = {9},
  pages   = {1016--1025},
  doi     = {10.1289/ehp.6740}
}

@book{bollen1989,
  author    = {Bollen, Kenneth A.},
  title     = {Structural Equations with Latent Variables},
  publisher = {Wiley},
  address   = {New York},
  year      = {1989},
  doi       = {10.1002/9781118619179}
}

@article{levy2009,
  author  = {Levy, Roy and Mislevy, Robert J. and Sinharay, Sandip},
  title   = {Posterior predictive model checking for multidimensionality in item response theory},
  journal = {Applied Psychological Measurement},
  year    = {2009},
  volume  = {33},
  number  = {7},
  pages   = {519--537},
  doi     = {10.1177/0146621608329504}
}

@article{brunkard2008,
  author  = {Brunkard, Joan and Namulanda, Gonza and Ratard, Raoult},
  title   = {Hurricane {K}atrina deaths, {L}ouisiana, 2005},
  journal = {Disaster Medicine and Public Health Preparedness},
  year    = {2008},
  volume  = {2},
  number  = {4},
  pages   = {215--223},
  doi     = {10.1097/DMP.0b013e31818aaf55}
}

@techreport{siegfried2026,
  author      = {Siegfried, N. R. R. and DeBree, S. and van Werkhoven, K. L. and Luukinen, B. and Sheff, S. E. and Vu, K. and Gilson, S. and Brown, J. A. and Janc, J. and Hartsell, J.},
  title       = {Hurricane {H}elene Flood Communication Research},
  institution = {RTI International},
  address     = {Research Triangle Park, NC},
  year        = {2026},
  url         = {https://www.rti.org/publication/hurricane-helene-flood-communication-research}
}

@misc{hawes2025,
  author       = {Hawes, Jennifer Berry and Simon, Mollie and Garibay, Cassandra},
  title        = {Prescient warnings about {H}elene didn't reach people in harm's way. {H}ere are 5 lessons for the next hurricane},
  howpublished = {ProPublica},
  year         = {2025},
  note         = {21 May 2025},
  url          = {https://www.propublica.org/article/hurricane-helene-lessons-evacuation-orders-messaging}
}

@article{gelman2006,
  author  = {Gelman, Andrew},
  title   = {Prior distributions for variance parameters in hierarchical models (comment on article by {B}rowne and {D}raper)},
  journal = {Bayesian Analysis},
  year    = {2006},
  volume  = {1},
  number  = {3},
  pages   = {515--534},
  doi     = {10.1214/06-BA117A}
}

@article{simpson2017,
  author  = {Simpson, Daniel and Rue, H{\aa}vard and Riebler, Andrea and Martins, Thiago G. and S{\o}rbye, Sigrunn H.},
  title   = {Penalising model component complexity: A principled, practical approach to constructing priors},
  journal = {Statistical Science},
  year    = {2017},
  volume  = {32},
  number  = {1},
  pages   = {1--28},
  doi     = {10.1214/16-STS576}
}

@book{bivand2013,
  author    = {Bivand, Roger S. and Pebesma, Edzer and G{\'o}mez-Rubio, Virgilio},
  title     = {Applied Spatial Data Analysis with {R}},
  edition   = {2},
  publisher = {Springer},
  address   = {New York},
  year      = {2013}
}

\clearpage

\section*{Supplementary Material}

\setcounter{section}{0}
\setcounter{equation}{0}
\setcounter{table}{0}
\setcounter{figure}{0}

\renewcommand{\thesection}{S\arabic{section}}
\renewcommand{\theequation}{S\arabic{equation}}
\renewcommand{\thetable}{S\arabic{table}}
\renewcommand{\thefigure}{S\arabic{figure}}

The main paper studies what drove evacuation during Hurricane Helene with a Bayesian spatial latent variable model, and uses a simulation built from the survey to show which parts of the model the data can identify. This supplement accompanies it with the survey items, details of the spatial priors, the full simulation design and results, and additional results for the Helene survey, in three parts.

The first part defines the model explicitly, along with Sections S1 and S2, gives background on the data and the spatial priors. Section S1 lists the wording and response categories of the fifteen items that measure threat perception, trust in warnings and protective action readiness, and of the evacuation question. Section S2 explains how the Moran eigenvector basis is built, why we keep the $11$ eigenvectors with Moran's $I$ above $0.3$ and how this choice changes with the threshold, and how the scaling constant of the intrinsic conditional autoregressive prior is computed.

The second part, Sections S3 to S10, gives the full design and results of the simulation study summarized in Section 4 of the main paper. Section S3 describes how the simulated populations and samples are built from the Helene survey, how the selection mechanism is tuned to match the variability of the survey weights, and how bias, coverage, interval scores and the recovery of county fields are measured. Sections S4 to S10 report seven studies, which were carried out in sequence, each motivated by the results of the one before. Study 1 compares ways of handling the sampling design under a BYM2 truth and shows that conditioning on the design variables works while weighting the likelihood does not, and that the split of county variation into smooth and unstructured parts cannot be learned from $48$ counties. Study 2 replaces BYM2 by a Moran eigenvector basis and fits a sequence of models of increasing complexity. Study 3 shows that the poor recovery of the county varying effect of trust in Study 2 came from one particular field draw rather than from anything specific to trust. Study 4 compares three ways of scaling the basis and finds that only a basis with estimated scale parameters converges, and that explaining county varying effects by a county covariate improves their recovery. Study 5 shows what goes wrong when county varying effects exist but are left out of the model, and checks that the conclusions hold under a scaled ICAR truth and model. Study 6 leaves out a county covariate and shows that the resulting bias follows the respondent weighted relation between the omitted and included covariates. Study 7 fits correctly specified models in which the residual correlations between the latent factors are estimated, and shows that this removes the bias in the effect of threat perception seen in Studies 1 to 6.

The third part, Section S11, gives additional results for the Helene survey. It reports convergence diagnostics for all fits, the failed attempt to let every item load on every factor, the estimated cross-loadings and method factor of the targeted measurement model, the posterior predictive checks of item correlations under both measurement models, and the full table of demographic effects, county exceedance probabilities, and the local cluster check of the evacuation field against its prior.

\section*{Model and notation}
\label{supp-sec:notation}

This section restates the model of the main paper and the notation used throughout the supplement. 

\paragraph{Data} The survey has $n = 1300$ respondents, indexed by $i = 1,\dots,n$, who live in $S = 48$ counties, indexed by $c = 1,\dots,S$. We write $c(i)$ for the county of respondent $i$ and $n_c$ for the number of respondents in county $c$. Each respondent has a survey weight $w_i > 0$, and the variability of the weights is summarized by the unequal weighting effect
\begin{equation*}
\mathrm{UWE} = \frac{n\sum_{i=1}^n w_i^2}{\big(\sum_{i=1}^n w_i\big)^2},
\tag{N1}\label{eq:N-uwe}
\end{equation*}
which is $3.5$ in the survey. Three latent factors are measured by $J = 15$ ordinal items, indexed by $j = 1,\dots,J$. These are threat perception (TP, four items), trust in warnings (SP, five items) and protective action readiness (PAP, six items), listed in Section~\ref{supp-sec:items}. We write $y_{ij} \in \{1,\dots,K_j\}$ for the response of respondent $i$ to item $j$, where $K_j$ is its number of categories, and $\ell(j) \in \{\TP,\SP,\PAP\}$ for the factor that item $j$ is designed to measure. The outcome $E_i \in \{1,\dots,K_E\}$, with $K_E = 4$, is the reported extent of evacuation. The vector $\bfx_i \in \mathbb{R}^P$, with $P = 37$, holds the design variables used to build the weights, namely indicators for age group, gender, Hispanic ethnicity, race, education, income and state and the interactions of male gender with age, ethnicity, race and education. $\IR_i$ is the amount of information and warnings respondent $i$ received, and $\BAR_i \in \mathbb{R}^3$ holds three standardized barrier indices. The vector $\bfz_c \in \mathbb{R}^{P_z}$ holds the county covariates, standardized across counties, and $\Z \in \mathbb{R}^{S\times P_z}$ has rows $\bfz_c^\top$. The adjacency matrix $\W \in \{0,1\}^{S\times S}$ has $W_{cc'} = 1$ if counties $c \neq c'$ share a border and $W_{cc} = 0$, with one added edge between Walton County, Georgia, and Oconee County, South Carolina, so that the graph is connected.

\paragraph{Measurement model} Let $\bfeta_i = (\eta_{i\TP},\eta_{i\SP},\eta_{i\PAP})^\top$ be the latent factors of respondent $i$. Each item follows a graded response model,
\begin{equation*}
\Pr(y_{ij} \ge k \mid \bfeta_i, \omega_i) = \logitinv\Big(\lambda_j\,\eta_{i\ell(j)} + \textstyle\sum_{\ell' \ne \ell(j)} \chi_{j\ell'}\,\eta_{i\ell'} + \delta_j\,\omega_i - \kappa_{j,k-1}\Big),
\tag{N2}\label{eq:N-grm}
\end{equation*}
for $k = 2,\dots,K_j$, where $\lambda_j > 0$ is the loading of item $j$ on its own factor, $\kappa_{j1} < \dots < \kappa_{j,K_j-1}$ are its thresholds, and $\chi_{j\ell'}$ is a cross-loading of item $j$ on another factor $\ell'$. The method factor $\omega_i \sim \Normal(0,1)$ is independent of $\bfeta_i$. It is shared by the two near duplicate trust items SP1 and SP2 with a common loading $\delta_j = \delta \ge 0$, and $\delta_j = 0$ for all other items. In the \emph{standard} measurement model all $\chi_{j\ell'}$ and $\delta$ are zero, so each item measures only its own factor. In the \emph{targeted} measurement model, used for the main results, the cross-loadings of TP1, TP4 and PAP6 on trust and the loading $\delta$ are free, and all other cross-loadings are zero. The simulation studies use the standard measurement model.

\paragraph{Latent factor model} The factors are
\begin{equation*}
\bfeta_i \sim \Normal_3(\bfmu_i, \R),
\qquad
\mu_{i\ell} = U_{c(i)\ell} + a_\ell\,\IR_i + \bfx_i^\top \bfgamma_\ell,
\qquad \ell \in \{\TP,\SP,\PAP\},
\tag{N3}\label{eq:N-struct}
\end{equation*}
where $U_{c\ell}$ is the effect of county $c$ on factor $\ell$, $a_\ell$ is the effect of information received on factor $\ell$ and $\bfgamma_\ell \in \mathbb{R}^P$ holds the effects of the design variables. The factors have no intercepts and unit residual variances, so $\R$ is a $3\times 3$ correlation matrix of residual correlations $R_{\ell\ell'}$.

\paragraph{Outcome model} Evacuation follows a cumulative logit model,
\begin{equation*}
\Pr(E_i \ge k \mid \bfeta_i) = \logitinv(\vartheta_i - \kappa^E_{k-1}), \qquad k = 2,\dots,K_E,
\tag{N4}\label{eq:N-outcome}
\end{equation*}
with thresholds $\kappa^E_1 < \kappa^E_2 < \kappa^E_3$ and linear predictor
\begin{equation*}
\vartheta_i = \phi_{c(i)} + \sum_{\ell} \big(b_\ell + D_{c(i)\ell}\big)\,\eta_{i\ell} + b_{\IR}\,\IR_i + \BAR_i^\top \bm b_{\BAR} + \bfx_i^\top \bfgamma_E + \bfz_{c(i)}^\top \bfbeta_z .
\tag{N5}\label{eq:N-linpred}
\end{equation*}
Here $\phi_c$ is the county intercept of evacuation, $b_\ell$ is the average effect of factor $\ell$, and the departure $D_{c\ell}$ is how much the effect of factor $\ell$ in county $c$ differs from $b_\ell$, so the effect in county $c$ is $b_\ell + D_{c\ell}$. The other terms are the effect $b_{\IR}$ of information received, the effects $\bm b_{\BAR}$ of the barriers, the effects $\bfgamma_E \in \mathbb{R}^P$ of the design variables and the effects $\bfbeta_z \in \mathbb{R}^{P_z}$ of the county covariates. We call the seven coefficients $a_\TP$, $a_\SP$, $a_\PAP$, $b_\TP$, $b_\SP$, $b_\PAP$ and $b_{\IR}$ the structural coefficients, the $b_\ell$ the average effects and the $a_\ell$ the paths.

\paragraph{County fields} The matrix $\U \in \mathbb{R}^{S\times 4}$ holds the three factor intercepts in its first three columns and $\bfphi = (\phi_1,\dots,\phi_S)^\top$ in its fourth, so $\bfphi = \U_{\cdot 4}$. The matrix $\D \in \mathbb{R}^{S\times 3}$ has columns $\D_{\cdot\ell} = (D_{1\ell},\dots,D_{S\ell})^\top$, the slope fields. Each column of $\U$ or $\D$ is called a county field. The departures are partly explained by the county covariates,
\begin{equation*}
\D_{\cdot\ell} = \Z\,\bfxi_\ell + \bm{r}_\ell,
\qquad \bm r_\ell^\top \mathbf{X}_s = \bm 0^\top,
\qquad \mathbf{X}_s = [\one, \Z],
\tag{N6}\label{eq:N-slopecov}
\end{equation*}
where $\bfxi_\ell \in \mathbb{R}^{P_z}$ holds the effects of the county covariates on the effect of factor $\ell$ and $\bm r_\ell$ is a residual field orthogonal to $\one$ and $\Z$.

\paragraph{Moran eigenvector basis} Let $\mathbf{P} = \I_S - S^{-1}\one\one^\top$. The eigendecomposition
\begin{equation*}
\mathbf{P}\W\mathbf{P} = \sum_{k=1}^{S} \nu_k\,\bm m_k \bm m_k^\top,
\qquad \nu_1 \ge \dots \ge \nu_S,
\tag{N7}\label{eq:N-eigen}
\end{equation*}
gives orthonormal eigenvectors $\bm m_k$ and eigenvalues $\nu_k$. We keep the $q = 11$ eigenvectors with Moran's $I$ above $0.3$ (Section~\ref{supp-sec:bases}) and write $\M = [\bm m_1,\dots,\bm m_q]$ and $\bm\Lambda = \diag(\nu_1,\dots,\nu_q)$. The intercept fields are
\begin{equation*}
\U_{\cdot m} = \tau_m\,\M\bm\Lambda^{1/2}\bfpsi_m,
\qquad \bfpsi_m \sim \Normal_q(\bm 0, \I_q),
\qquad m = 1,\dots,4,
\tag{N8}\label{eq:N-basisU}
\end{equation*}
with scales $\tau_m > 0$, where $m = 1,2,3$ are the TP, SP and PAP intercepts and $m = 4$ is the evacuation intercept. For the residual slope fields, a second basis $\M_s$ with eigenvalues $\bm\Lambda_s$ is built in the same way from $\mathbf{P}_s\W\mathbf{P}_s$, with $q_s = 11$ eigenvectors, where
\begin{equation*}
\mathbf{P}_s = \I_S - \mathbf{X}_s(\mathbf{X}_s^\top\mathbf{X}_s)^{-1}\mathbf{X}_s^\top,
\qquad
\bm r_\ell = \sigma_\ell\,\M_s\bm\Lambda_s^{1/2}\bfalpha_\ell,
\qquad \bfalpha_\ell \sim \Normal_{q_s}(\bm 0, \I_{q_s}),
\tag{N9}\label{eq:N-basisD}
\end{equation*}
with scales $\sigma_\ell > 0$. The subscript $s$ on $\mathbf{P}_s$, $\M_s$ and $\mathbf{X}_s$ refers to the slope fields.

\paragraph{Scaled ICAR prior} Let $\Q = \diag(\W\one) - \W$ be the graph Laplacian. A field $\bm v \in \mathbb{R}^S$ follows the intrinsic conditional autoregressive prior, written $\bm v \sim \mathrm{ICAR}(\W)$, if
\begin{equation*}
p(\bm v) \propto \exp\Big(-\frac12\,\bm v^\top\Q\bm v\Big),
\qquad \one^\top\bm v = 0 .
\tag{N10}\label{eq:N-icar}
\end{equation*}
With the scaling constant $s$ of Section~\ref{supp-sec:bases}, the alternative to \eqref{eq:N-basisU} and \eqref{eq:N-basisD} is
\begin{equation*}
\U_{\cdot m} = \tau_m\,s^{-1/2}\bm v_m,
\qquad
\bm r_\ell = \sigma_\ell\,s^{-1/2}\,\mathbf{P}_s\bm v^{D}_\ell,
\tag{N11}\label{eq:N-icarfields}
\end{equation*}
with independent fields $\bm v_m, \bm v^D_\ell \sim \mathrm{ICAR}(\W)$.

\paragraph{Priors} The main priors are $\lambda_j \sim \Normal(1,1)$ truncated to positive values, $\chi_{j\ell'} \sim \Normal(0, 0.5^2)$, $\delta$ half normal with scale $1$, $a_\ell, b_\ell, b_{\IR} \sim \Normal(0,1)$, $\bfgamma_\ell, \bfgamma_E, \bm b_{\BAR}, \bfbeta_z \sim \Normal(\bm 0, \I)$, $\R \sim \mathrm{LKJ}(2)$, $\tau_m$ half normal with scale $1$, $\sigma_\ell$ half normal with scale $0.3$ and $\bfxi_\ell \sim \Normal(\bm 0, 0.5^2\I)$. The first threshold of each item has a $\Normal(0, 2.5^2)$ prior and the gaps between thresholds have half normal priors with scale $2.5$. The evacuation thresholds have independent $\Normal(0, 2.5^2)$ priors restricted to be ordered.

\paragraph{Conventions used in the simulation} A star marks a true value, as in $\bm\theta^\star$, and a hat marks a posterior mean. In Studies 2 to 7 there is one county covariate in the outcome, the standardized share of households without a vehicle, written $\bfz_s \in \mathbb{R}^S$ with entries $z_{s,c}$, so $\beta_z$ is a scalar. From Study 4 on, the same covariate explains the departures, so $\Z = \bfz_s$ in \eqref{eq:N-slopecov} and each $\xi_\ell$ is a scalar. Model labels M1 to M5 in Study 1 are local to that study. From Study 2 on, M6 has a common effect for each factor, M7 adds county varying effects on the scaled basis, M7zr adds the covariate term and residual basis of \eqref{eq:N-slopecov}, and M8zr is M7zr with $\R$ estimated rather than fixed at $\I_3$.

\section{Survey items}
\label{supp-sec:items}

Table~\ref{tab:items} gives the wording and response categories of the items that measure threat perception, trust in warnings and protective action readiness, and of the evacuation question used as the outcome.

\begin{table}[H]
\caption{Items of the three latent factors and the evacuation outcome.}
\label{tab:items}
\centering
\scriptsize
\begin{adjustbox}{max width=\linewidth}
\begin{tabular}{p{0.08\linewidth} p{0.84\linewidth}}
\toprule
Item & Wording \\
\midrule
\multicolumn{2}{l}{\textit{Threat perception. Strongly disagree, disagree, neutral, agree, strongly agree.}}\\
TP1 & I thought that Hurricane Helene and related flooding risks were likely to happen in my area.\\
TP2 & I thought that Hurricane Helene and related flooding risks could cause major damage to my home.\\
TP3 & I thought that Hurricane Helene and related flooding risks could injure me or other family members.\\
TP4 & I thought that Hurricane Helene and related flooding risks could cause catastrophic destruction to my area.\\
\midrule
\multicolumn{2}{l}{\textit{Trust in warnings. Strongly disagree, disagree, neutral, agree, strongly agree.}}\\
SP1 & I trusted weather forecasts on Helene-related flooding threats when they were issued.\\
SP2 & I trusted emergency information (e.g., evacuation, risks) for Helene-related flooding threats when they were issued.\\
SP3 & The emergency forecasts and warnings for Helene-related threats in general were accurate.\\
SP4 & The words and language used to communicate emergency information (e.g. warnings, watch, seek shelter) was easy to understand.\\
SP5 & The methods of receiving flood warning messages are effective for taking protective action.\\
\midrule
\multicolumn{2}{l}{\textit{Protective action. During landfall, not at all, a little, somewhat, a great deal.}}\\
PAP1 & I checked my emergency kit and supplies (first aid kit, flashlight, power chargers).\\
PAP2 & I set up weather alert systems for flood hazard alerts (cell phone alerts, NOAA radio).\\
PAP3 & I had an evacuation/sheltering plan and designated safe location for Helene-related flooding.\\
PAP4 & I informed friends, family, and household members of flooding risks.\\
PAP5 & I made changes to my home or property to protect it from flood hazards.\\
PAP6 & I made sure my car has a full tank of gas.\\
\midrule
\multicolumn{2}{l}{\textit{Outcome. During landfall, not at all, a little, somewhat, a great deal.}}\\
Evacuation & I evacuated the area to a safer location.\\
\bottomrule
\end{tabular}
\end{adjustbox}
\end{table}

\section{Spatial bases and ICAR scaling}
\label{supp-sec:bases}

\paragraph{Global Moran's $I$} For an areal spatial field $\bm f \in \mathbb{R}^S$ with mean $\bar f = S^{-1}\one^\top\bm f$, Moran's $I$ is
\begin{equation}
I(\bm f) = \frac{S}{\one^\top\W\one}\,\frac{\sum_{c,c'}W_{cc'}(f_c - \bar f)(f_{c'} - \bar f)}{\sum_c (f_c - \bar f)^2},
\label{eq:moran}
\end{equation}
where $\one^\top\W\one$ is twice the number of neighboring pairs. This statistic is positive when neighboring counties have similar values as it summarizes spatial autocorrelation over the whole map. For the orthonormal eigenvectors $\bm m_k$ in the main manuscript, equation 3.7 (M3.7), $I(\bm m_k) = S\nu_k/(\one^\top\W\one)$.

\paragraph{Choice of the rank} Of the $48$ eigenvectors, $18$ have positive Moran's $I$. We keep the $q = 11$ eigenvectors with $I(\bm m_k) > 0.3$. They span Moran's $I$ values from $0.32$ to $1.09$ and account for $87\%$ of the positive spectrum, $\sum_{k\le q}\nu_k / \sum_{k:\nu_k>0}\nu_k$. The rank changes little with the threshold (Table~\ref{tab:rank}). The eigenvalues decline without a sharp break, and the cumulative share reaches $80\%$ at $q = 10$ and $90\%$ at $q = 12$.

\begin{table}[h]
\caption{Retained rank $q$ for different thresholds on the Moran's $I$ of each eigenvector.}
\label{tab:rank}
\centering
\small
\begin{tabular}{lccccc}
\toprule
Threshold & 0.20 & 0.25 & 0.30 & 0.40 & 0.50 \\
\midrule
Retained rank $q$ & 13 & 12 & 11 & 10 & 8 \\
\bottomrule
\end{tabular}
\end{table}

\paragraph{Standard deviation of a basis field} We measure how much a county field $\bm f$ varies by its standard deviation across counties, $\sd(\bm f) = \{S^{-1}\sum_{c}(f_c - \bar f)^2\}^{1/2}$. Under \eqref{eq:N-basisU} every intercept field sums to zero over counties, and its expected squared standard deviation is
\begin{equation}
\mathbb{E}\Big[\frac1S\sum_{c=1}^S U_{cm}^2\Big] = \frac{\tau_m^2}{S}\sum_{k=1}^{q}\nu_k ,
\label{eq:realised}
\end{equation}
so $\tau_m$ sets the standard deviation of the field and the eigenvalues set how its variance is shared among the basis patterns.

\paragraph{The ICAR scaling constant} Let $\bm\Sigma = \Q^{-}$ be the generalized inverse of the graph Laplacian $\Q$. The covariance of the ICAR field under the sum to zero constraint is
\begin{equation}
\tilde{\bm\Sigma} = \bm\Sigma - \bm\Sigma\one(\one^\top\bm\Sigma\one)^{-1}\one^\top\bm\Sigma,
\label{eq:constrained}
\end{equation}
and the scaling constant is the geometric mean of its diagonal \citep{sorbye2014},
\begin{equation}
s = \exp\Big(\frac1S\sum_{c=1}^S \log \tilde\Sigma_{cc}\Big).
\label{eq:scale}
\end{equation}
On the graph of the $48$ counties, $s = 0.612$, with the constant used only for standardizing the field. The standard deviation of the field across counties is set by $\tau_m$ or $\sigma_\ell$, which are learned from the data.

\section{Simulation design and evaluation criteria}
\label{supp-sec:design}

The simulation follows five steps. Population members are indexed by $i = 1,\dots,N_{\mathrm{pop}}$.

\paragraph{Step 1. Truth} The generating model of a study is fitted to the Helene survey. Posterior means, and posterior medians for thresholds, are fixed as the true values $\bm\theta^\star$.

\paragraph{Step 2. Population} A respondent with weight $w_i$ stands for about $w_i$ people. Each respondent $i$ is copied
\begin{equation}
t_i = \Big\lceil N_{\mathrm{pop}}\,\frac{w_i}{\sum_{k=1}^n w_k}\Big\rceil
\label{eq:replicate}
\end{equation}
times, which gives $N_{\mathrm{pop}} \approx 50{,}000$. Copying in proportion to the weight makes the population characteristics follow the region rather than the sample. Each copy keeps the demographics, barriers and county of its donor. Information received is jittered as $\IR_i + \epsilon_i$, with $\epsilon_i \sim \Normal(0, 0.05^2)$, to avoid exact duplicates.

 \paragraph{Step 3. Responses} County fields, latent factors, item responses and evacuation outcomes are generated for every member of the population. For the county fields, the scale parameters $\tau_m$ and $\sigma_\ell$ are kept at their values in $\bm\theta^\star$, and only the spatial patterns are drawn from the prior. Under the Moran basis these are the coefficients $\bfpsi_m$ and $\bfalpha_\ell$ in \eqref{eq:N-basisU} and \eqref{eq:N-basisD}, and under the ICAR prior they are the fields $\bm v_m$ and $\bm v^D_\ell$ in \eqref{eq:N-icarfields}. Repeating this step yields a new spatial field with same amount of variation but a different pattern on the map.

\paragraph{Step 4. Informative selection} Samples are drawn with inclusion probabilities
\begin{equation}
\pi_i = \logitinv(d_0 + d_1 h_i),
\qquad
h_i = -0.6\,\std(\mathrm{income})_i - 0.4\,\std(\mathrm{education})_i ,
\label{eq:selection}
\end{equation}
where $\std(\cdot)$ centers a variable and scales it to unit standard deviation over the population. Sample weights are $w_i \propto 1/\pi_i$, scaled to sum to $n$. The constants $d_0$ and $d_1$ are chosen so that the expected sample size is the target and the unequal weighting effect is $3.51$, its value in the survey. Because $h_i$ uses only income and education, which are in $\bfx_i$, selection is ignorable given $\bfx_i$. With $\bm y_i = (y_{i1},\dots,y_{iJ})^\top$ being the responses of member $i$ to the $J$ items and $\mathcal{S}_n$ denoting the set of sampled population members,
\begin{equation}
p\big(\bfeta_i, \bm y_i, E_i \mid \bfx_i, i \in \mathcal{S}_n\big) = p\big(\bfeta_i, \bm y_i, E_i \mid \bfx_i\big).
\label{eq:ignorable}
\end{equation}

\paragraph{Step 5. Fitting} Each model is fitted in Stan to each sample, comprising four chains of $500$ warm-up and $500$ sampling iterations with a target acceptance rate of $0.95$. We use $n = 1300$, as in the survey, with a median of $9$ to $12$ respondents per county, and $n = 5000$, with a median of about $36$.

\paragraph{Scale correction} The latent factors are identified only up to scale. Replacing $\eta_{i\ell}$ by $\eta_{i\ell}/g$ and $(\lambda_j, b_\ell)$ by $(g\lambda_j, g b_\ell)$ does not change the likelihood. We therefore compare the corrected estimate
\begin{equation}
\hat b_\ell^{\,\mathrm{sc}} = \hat g_\ell\,\hat b_\ell,
\qquad
\hat g_\ell = \Big(\prod_{j \in \mathcal{J}_\ell}\frac{\lambda_j^\star}{\hat\lambda_j}\Big)^{1/|\mathcal{J}_\ell|},
\label{eq:scalecorr}
\end{equation}
with the truth, where $\mathcal{J}_\ell = \{j : \ell(j) = \ell\}$ is the set of items of factor $\ell$.

\paragraph{Bias, coverage and interval score} For each parameter, we report the mean bias of the posterior mean over replicates and the coverage of the $90\%$ credible interval. With $10$ replicates, the Monte Carlo standard error of a coverage near $0.9$ is about $0.095$. For an interval $[\underline\theta, \overline\theta]$ and truth $\theta$, the interval score of \citet{gneiting2007} with $\alpha = 0.1$ is
\begin{equation}
\IS_\alpha = (\overline\theta - \underline\theta) + \frac{2}{\alpha}(\underline\theta - \theta)\,\mathbb{1}\{\theta < \underline\theta\} + \frac{2}{\alpha}(\theta - \overline\theta)\,\mathbb{1}\{\theta > \overline\theta\}.
\label{eq:IS}
\end{equation}
The relative interval score $\RIS = \IS_\alpha/|\theta|$ enables the comparison of parameters across different orders of magnitude. For county fields, we divide by the realized standard deviation of the field. Unlike coverage, the interval score also penalizes intervals that are too wide.

\paragraph{Spatial field recovery} For a county field $\bm f \in \mathbb{R}^S$ and its posterior mean $\hat{\bm f}$ we report $\cor(\hat{\bm f}, \bm f)$, which shows whether high and low counties are placed correctly, and the least squares slope of $\hat{\bm f}$ on $\bm f$, which shows whether the spread of the spatial field across counties is recovered. A slope below one is indicative of shrinkage. Moran's $I$ (\ref{eq:moran}) is computed on the posterior mean field and at every posterior draw, with draw level values giving a posterior distribution, and its $5\%$ and $95\%$ quantiles give the $90\%$ interval used for coverage. The two differ because $I$ is not linear and the mean field is smoother than any single draw.

\paragraph{Local clusters} Whereas the global Moran's $I$ gives one number for the entire spatial field, the local Moran statistic \citep{anselin1995} gives one value per county,
\begin{equation}
I_c(\bm f) = \frac{f_c - \bar f}{S^{-1}\sum_{c'}(f_{c'} - \bar f)^2}\sum_{c'}\tilde W_{cc'}(f_{c'} - \bar f),
\qquad \tilde W_{cc'} = W_{cc'}\Big/\textstyle\sum_{c''}W_{cc''},
\label{eq:lisa}
\end{equation}
with row standardized weights $\tilde\W$. It is computed with the \texttt{spdep} package \citep{bivand2013}, using its normal approximation $p$ value, which is two sided. A county with $I_c > 0$ and $p \le 0.1$ is called high high if $f_c > \bar f$ and low low if $f_c < \bar f$. Counties with $I_c < 0$ and $p \le 0.1$ (high low and low high outliers) are also classified but not reported.

\section{Study 1. Design handling under a BYM2 truth}
\label{supp-sec:study1}

\paragraph{Truth} The truth uses BYM2 fields \citep{riebler2016} for the evacuation intercept, the three factor intercepts and a county varying trust effect. For a spatial field $\bfphi \in \mathbb{R}^S$,
\begin{equation}
\phi_c = \sigma_\phi\Big(\sqrt{\rho/s}\;u^{\mathrm{str}}_c + \sqrt{1-\rho}\;u^{\mathrm{un}}_c\Big),
\qquad \bm u^{\mathrm{str}} \sim \mathrm{ICAR}(\W),\quad u^{\mathrm{un}}_c \sim \Normal(0,1),
\label{eq:bym2}
\end{equation}
where $\sigma_\phi > 0$ is the overall scale and $\rho \in [0,1]$ is the share of variance that is spatially structured. The trust effect varies with BYM2 scale $0.113$, so it ranges from about $-0.90$ to $-0.67$. The other effects do not vary, and there is no county covariate. The latent residual correlations are
\begin{equation}
\R^\star = \begin{pmatrix} 1 & 0.34 & 0.45 \\ 0.34 & 1 & 0.25 \\ 0.45 & 0.25 & 1 \end{pmatrix}.
\label{eq:Rtrue}
\end{equation}

\paragraph{Fitted models} Five models are fitted (Table~\ref{tab:s1models}). All assume $\R = \I_3$ and a common trust effect, so all are wrong in the same two ways and none has an advantage by construction. All fits were kept, with no divergent transitions and a largest $\Rhat$ of $1.015$ at $n = 1300$ and $1.019$ at $n = 5000$.

\begin{table}[h]
\caption{Study 1. Fitted models. M5 multiplies each log likelihood term by $w_i$.}
\label{tab:s1models}
\centering
\small
\begin{tabular}{llccc}
\toprule
Model & Design handling & $\bfx_i$ & BYM2 county effect & Weights \\
\midrule
M1 & none & no & no & no \\
M2 & conditioning & yes & no & no \\
M3 & spatial only & no & yes & no \\
M4 & conditioning and spatial & yes & yes & no \\
M5 & pseudo-likelihood & no & yes & yes \\
\bottomrule
\end{tabular}
\end{table}

\begin{table}[h]
\caption{Study 1. Performance averaged over the seven structural coefficients, raw and scale corrected (sc). Nominal coverage is $0.90$. $\hat g_\SP$ is the scale correction for trust at $n = 1300$.}
\label{tab:s1overall}
\centering
\small
\begin{tabular}{l ccccc c cccc}
\toprule
& \multicolumn{5}{c}{$n = 1300$} && \multicolumn{4}{c}{$n = 5000$}\\
\cmidrule{2-6}\cmidrule{8-11}
Model & bias & cov. & bias (sc) & cov. (sc) & $\hat g_\SP$ && bias & cov. & cov. (sc) & RIS \\
\midrule
M1 & 0.078 & 0.729 & 0.074 & 0.757 & 0.966 && 0.089 & 0.357 & 0.571 & 1.747 \\
M2 & 0.054 & 0.814 & 0.048 & 0.871 & 1.046 && 0.052 & 0.671 & 0.671 & 1.066 \\
M3 & 0.064 & 0.814 & 0.060 & 0.771 & 0.974 && 0.080 & 0.400 & 0.571 & 1.597 \\
M4 & 0.036 & 0.843 & 0.029 & 0.886 & 1.049 && 0.040 & 0.714 & 0.729 & 0.940 \\
M5 & 0.055 & 0.543 & 0.058 & 0.486 & 1.035 && 0.073 & 0.286 & 0.386 & 1.862 \\
\bottomrule
\end{tabular}
\end{table}

\paragraph{Structural coefficients} At $n = 1300$ the design variables and the spatial term each reduce bias, and they reduce it most together, from $0.078$ in M1 to $0.036$ in M4 (Table~\ref{tab:s1overall}). Pseudo-likelihood (M5) has moderate bias but coverage of only $0.543$, about four Monte Carlo standard errors below nominal. At $n = 5000$ the order of the models is the same and M4 is the only model with $\RIS < 1$. Coverage falls for every model because the bias does not shrink with $n$ while the intervals do. The bias comes from the shared misspecification. Wide intervals at $n = 1300$ tend to hide the bias. Models without $\bfx_i$ also need a larger scale correction at $n = 5000$.

\begin{table}[h]
\caption{Study 1. Identification of $\rho$ (true value $0.514$, prior standard deviation $0.224$ under $\mathrm{Beta}(2,2)$) and recovery of the evacuation field $\bfphi$. The SD ratio is the posterior standard deviation of $\rho$ divided by the prior one.}
\label{tab:s1spatial}
\centering
\small
\begin{tabular}{l ccc c ccc}
\toprule
& \multicolumn{3}{c}{$n = 1300$} && \multicolumn{3}{c}{$n = 5000$}\\
\cmidrule{2-4}\cmidrule{6-8}
Model & SD ratio & $\cor(\hat\bfphi,\bfphi)$ & RMSE && SD ratio & $\cor(\hat\bfphi,\bfphi)$ & RMSE \\
\midrule
M3 & 0.918 & 0.708 & 0.293 && 0.863 & 0.727 & 0.285 \\
M4 & 0.947 & 0.678 & 0.312 && 0.878 & 0.787 & 0.250 \\
M5 & 0.933 & 0.375 & 0.597 && 0.895 & 0.517 & 0.436 \\
\bottomrule
\end{tabular}
\end{table}

\paragraph{Spatial recovery} The mixing parameter $\rho$ is not identified, and more respondents do not help (Table~\ref{tab:s1spatial}). At this stage of the study, we suspect that the number of counties might be the limiting factor that hinders the learning of the spatial mixing parameter, with more extensive experimentation required to confirm this. All spatial models put most posterior mass of the global Moran's $I$ of $\bfphi$ above zero, but none comes close to the true value of $0.637$. In one sample at $n = 1300$, the draw level values are $0.349$, $0.227$ and $0.143$ for M3, M4 and M5. Each county effect rests on few respondents and is shrunk towards zero, more strongly in counties with fewer respondents. This uneven shrinkage, together with the posterior uncertainty in each draw, makes neighboring counties less alike than in the truth and lowers the global Moran's $I$. Weighting the likelihood again makes the county map less accurate, since M5 recovers $\bfphi$ with a correlation of $0.375$ against $0.68$ to $0.71$ for the other spatial models, and the gap remains at $n = 5000$ (Table~\ref{tab:s1spatial}). Local clusters (\ref{eq:lisa}) of the posterior mean field are also unstable as across ten samples at $n = 5000$, M4 places $32$ counties in a cluster at least once but only $2$ in every sample (Table~\ref{tab:s1stability}), so a single cluster map mostly reflects the particular sample.

\begin{table}[h]
\caption{Study 1. Stability of local Moran clusters over ten replicates at $n = 5000$. “Ever” counts counties put in the cluster at least once and “always” counts those put in it every time.}
\label{tab:s1stability}
\centering
\small
\begin{tabular}{lccccc}
\toprule
Model & High high always & High high ever & Low low always & Low low ever & Mean stability \\
\midrule
M3 & 3 & 10 & 0 & 14 & 0.233 \\
M4 & 0 & 17 & 2 & 15 & 0.342 \\
M5 & 0 & 13 & 0 & 16 & 0.175 \\
\bottomrule
\end{tabular}
\end{table}

\paragraph{Conclusion} Conditioning together with a spatial effect (M4) is preferred. Pseudo-likelihood should not be used for interval estimation here, and the split of county variation into structured and unstructured parts cannot be learned with $48$ counties.

\section{Study 2. A Moran eigenvector basis and a model ladder}
\label{supp-sec:study2}

\paragraph{Changes to the truth} Because $\rho$ was not identified, BYM2 is replaced by the Moran basis with equal coefficient variances,
\begin{equation}
\U = \M\bm\Psi\diag(\bftau),
\qquad
\bfphi = \U_{\cdot 4} + \sigma_u\bm e,
\qquad
\D = \M\mathbf{A}\diag(\bm\sigma),
\label{eq:basis_equal}
\end{equation}
where $\bm\Psi \in \mathbb{R}^{q\times 4}$ and $\mathbf{A} \in \mathbb{R}^{q\times 3}$ have independent standard normal entries, $\bm e \sim \Normal_S(\bm 0, \I_S)$ is an independent county term with scale $\sigma_u > 0$, $\bftau \in \mathbb{R}^4$ holds the intercept scales and $\bm\sigma \in \mathbb{R}^3$ holds the slope scales. All three factor effects now vary, and county covariates enter the outcome. The split between $\tau_4$ and $\sigma_u$ plays a role close to that of $\rho$.

\paragraph{Fitted models} Seven models are fitted, each adding one variation to the one before (Table~\ref{tab:s2models}). All structural coefficients had $\Rhat \le 1.02$ with no divergences. M1 and M5 each lost one replicate at $n = 5000$ to slow mixing.

\begin{table}[h]
\caption{Study 2. The fitted models.}
\label{tab:s2models}
\centering
\small
\begin{tabular}{llcccc}
\toprule
Model & Description & $\bfx_i$ & County effect & $\bfz_c$ & Varying effects \\
\midrule
M1 & none & no & none & no & no \\
M2 & design & yes & none & no & no \\
M3 & BYM2 only & no & BYM2 & no & no \\
M4 & design and BYM2 & yes & BYM2 & no & no \\
M5 & design and basis & yes & basis & no & no \\
M6 & and county covariates & yes & basis & yes & no \\
M7 & and varying effects & yes & basis & yes & yes \\
\bottomrule
\end{tabular}
\end{table}

\begin{table}[h]
\caption{Study 2. Scale corrected performance averaged over the seven structural coefficients.}
\label{tab:s2overall}
\centering
\small
\begin{tabular}{l cccc c cccc}
\toprule
& \multicolumn{4}{c}{$n = 1300$} && \multicolumn{4}{c}{$n = 5000$}\\
\cmidrule{2-5}\cmidrule{7-10}
Model & bias & RMSE & cov. & RIS && bias & RMSE & cov. & RIS \\
\midrule
M1 & 0.057 & 0.084 & 0.857 & 1.097 && 0.043 & 0.057 & 0.778 & 0.858 \\
M2 & 0.041 & 0.086 & 0.843 & 1.071 && 0.022 & 0.045 & 0.871 & 0.584 \\
M3 & 0.050 & 0.088 & 0.829 & 1.129 && 0.048 & 0.063 & 0.729 & 1.034 \\
M4 & 0.040 & 0.089 & 0.857 & 1.098 && 0.025 & 0.049 & 0.829 & 0.678 \\
M5 & 0.040 & 0.088 & 0.829 & 1.112 && 0.025 & 0.051 & 0.841 & 0.731 \\
M6 & 0.043 & 0.089 & 0.843 & 1.132 && 0.024 & 0.049 & 0.857 & 0.669 \\
M7 & 0.045 & 0.094 & 0.843 & 1.135 && 0.030 & 0.054 & 0.857 & 0.730 \\
\bottomrule
\end{tabular}
\end{table}

\paragraph{Structural coefficients} Conditioning on the design variables is important (refer to Table~\ref{tab:s2overall}). At $n = 1300$, the models cannot be told apart with ten replicates. However, at $n = 5000$, the two models without $\bfx_i$ (M1 and M3) have about twice the bias of the others, and for the trust effect the coverage of their intervals is zero before the scale correction (\ref{eq:scalecorr}). The basis representation loses no accuracy compared with BYM2, since M4 and M5 agree in bias to within $0.001$, while the basis uses $44$ coefficients and five scales instead of $384$ county effects and eight hyperparameters. Adding varying effects did not improve the coefficients in this study.

\paragraph{County fields} At $n = 5000$ the correlation between estimated and true evacuation fields is $0.62$ to $0.75$, but the shrinkage slopes are $0.28$ to $0.64$. The models rank counties fairly well but shrink the differences between county variation by a factor of two to three. Global Moran's $I$ computed at each posterior draw of $\bfphi$ and then averaged is much lower than Moran's $I$ of the posterior mean field, because averaging over draws smooths the field and so raises its spatial autocorrelation. Under the basis, its posterior is bimodal, with mass near zero and near $0.62$, which reflects a trade-off between $\tau_4$ and $\sigma_u$.

\begin{table}[h]
\caption{Study 2. Recovery of the varying effects in M7. Correlation between estimated and true departures and the estimated scale $\hat\sigma_\ell$.}
\label{tab:s2svc}
\centering
\small
\begin{tabular}{l cc c cc}
\toprule
& \multicolumn{2}{c}{$\cor(\hat\D_{\cdot\ell},\D_{\cdot\ell})$} & & \multicolumn{2}{c}{$\hat\sigma_\ell$}\\
\cmidrule{2-3}\cmidrule{5-6}
Factor & $n = 1300$ & $n = 5000$ & $\sigma_\ell^\star$ & $n = 1300$ & $n = 5000$\\
\midrule
Threat perception & 0.364 & 0.568 & 0.233 & 0.210 & 0.172 \\
Trust & 0.113 & $-0.012$ & 0.158 & 0.206 & 0.165 \\
Protective action & 0.474 & 0.635 & 0.242 & 0.283 & 0.315 \\
\bottomrule
\end{tabular}
\end{table}

\paragraph{Varying effects} More respondents improve the threat perception and protective action maps but not the trust map (Table~\ref{tab:s2svc}). For trust the scale is learned but the location is not. The varying effects also compete with the evacuation field. Its shrinkage slope falls from $0.51$ in M6 to $0.28$ in M7 at $n = 5000$.

\begin{table}[h]
\caption{Study 2. Auxiliary parameters in M7, ordered by RIS at $n = 1300$.}
\label{tab:s2aux}
\centering
\small
\begin{tabular}{l c cc c cc}
\toprule
& & \multicolumn{2}{c}{$n = 1300$} && \multicolumn{2}{c}{$n = 5000$}\\
\cmidrule{3-4}\cmidrule{6-7}
Parameter & Truth & Estimate & RIS && Estimate & RIS\\
\midrule
Seven structural coefficients & & & 1.09 && & 0.77\\
$\tau_1$ (TP intercept) & 0.158 & 0.237 & 4.27 && 0.298 & 3.81\\
$\beta_z$ & $-0.114$ & $-0.142$ & 3.43 && $-0.127$ & 1.94\\
$\tau_3$ (PAP intercept) & 0.163 & 0.206 & 3.42 && 0.188 & 1.75\\
$\sigma_\SP$ & 0.158 & 0.206 & 2.84 && 0.165 & 2.05\\
$\sigma_u$ & 0.166 & 0.211 & 2.48 && 0.153 & 1.65\\
$\sigma_\PAP$ & 0.242 & 0.283 & 2.21 && 0.315 & 1.67\\
$\tau_4$ (evacuation intercept) & 0.508 & 0.513 & 2.00 && 0.355 & 1.33\\
$\sigma_\TP$ & 0.233 & 0.210 & 1.97 && 0.172 & 1.56\\
$\tau_2$ (SP intercept) & 0.258 & 0.297 & 1.67 && 0.332 & 1.25\\
\bottomrule
\end{tabular}
\end{table}

\paragraph{What the data cannot support} Every spatial scale has a much larger RIS than the structural coefficients, although coverage is $0.60$ to $1.00$ (Table~\ref{tab:s2aux}). Intervals for positive parameters under half normal priors start near zero and are wide enough to catch small true values. The county covariate effect is nearly unbiased but its interval is two to three times the magnitude of the effect.

\section{Study 3. The trust effect and several spatial field draws}
\label{supp-sec:study3}

Study 2 used one spatial field realization. This study asks whether the failure for the trust map is a property of the model or of that draw.

\paragraph{Signal to noise} Factor scores within counties are measured well, with reliabilities of $0.89$, $0.91$ and $0.85$ for TP, SP and PAP, so the limit is the small variation of the county fields. Table~\ref{tab:s3snr} compares the realized standard deviation of each slope field with the median per county standard error from the Fisher information of the true outcome model. Trust has half the realized variation of the other factors with similar noise, and recovery follows the signal to noise ratio.

\begin{table}[h]
\caption{Study 3. Signal to noise of the departures on the original field. SNR is the realized SD divided by the median per county standard error.}
\label{tab:s3snr}
\centering
\small
\begin{tabular}{l cccc c cc}
\toprule
& & & & & & \multicolumn{2}{c}{Recovery}\\
\cmidrule{7-8}
Factor & $\sigma_\ell^\star$ & Realized SD & Per county SE & SNR && $n = 1300$ & $n = 5000$\\
\midrule
Protective action & 0.242 & 0.135 & 0.34 & 0.40 && 0.47 & 0.64\\
Threat perception & 0.233 & 0.127 & 0.44 & 0.29 && 0.36 & 0.57\\
Trust & 0.158 & 0.070 & 0.46 & 0.15 && 0.11 & $-0.01$\\
\bottomrule
\end{tabular}
\end{table}

\paragraph{Slope fields with more variation} To study how recovery depends on the amount of variation in a slope field, the scale of the trust slope field was multiplied by $1$, $2$ and $3$ on three spatial field draws, the original draw and two new ones, with three samples each. On every draw, recovery improves as the variation of the field increases (Table~\ref{tab:s3sens}). At the original scale, the correlation between the estimated and true trust slope fields is about $0.55$ on the two new draws, similar to that of the other factors. The poor recovery of the trust slope field in Study 2 therefore came from that particular field draw, which happened to have little variation, and not from anything about trust as a factor.

\begin{table}[h]
\caption{Study 3. Recovery of $\D_{\cdot\SP}$ (correlation with the truth) as its scale is multiplied.}
\label{tab:s3sens}
\centering
\small
\begin{tabular}{lccc}
\toprule
Field & $\times 1$ & $\times 2$ & $\times 3$\\
\midrule
Original & $-0.10$ & 0.23 & 0.57\\
Second & 0.54 & 0.65 & 0.76\\
Third & 0.55 & 0.79 & 0.87\\
\bottomrule
\end{tabular}
\end{table}

\paragraph{Four spatial field draws} M7 was refitted on four field draws with ten samples each at $n = 5000$. All $40$ fits were kept. Structural coefficients are recovered well except $b_\TP$ (Table~\ref{tab:s3struct}). The trust map is recovered on three of the four draws (Table~\ref{tab:s3fields}). County intervals are wide, with widths of $0.26$ to $0.31$, and for trust, each interval is wider than the range of the true departures. The true Moran's $I$ of the evacuation field ranges from $0.29$ to $0.77$ across draws, but the draw level estimates stay between $0.33$ and $0.47$ whatever the truth (Table~\ref{tab:s3moran}). The true global Moran's $I$ of the evacuation field ranges from $0.29$ to $0.77$ across draws, but the draw level estimates stay between $0.33$ and $0.47$ whatever the truth (Table~\ref{tab:s3moran}), reflecting the trade-off between the smooth basis and the independent county term seen in Study 2 rather than the true field.

\begin{table}[h]
\caption{Study 3. Scale corrected recovery of the structural coefficients in M7, pooled over four draws and $40$ samples.}
\label{tab:s3struct}
\centering
\small
\begin{tabular}{l ccc}
\toprule
Coefficient & Truth & Bias & Coverage\\
\midrule
$a_\TP$ & 0.596 & $-0.002$ & 0.85\\
$a_\SP$ & 0.371 & $-0.006$ & 0.85\\
$a_\PAP$ & 1.116 & 0.000 & 0.95\\
$b_{\IR}$ & 0.529 & 0.009 & 0.90\\
$b_\SP$ & $-0.759$ & 0.013 & 0.925\\
$b_\PAP$ & 1.193 & 0.009 & 0.725\\
$b_\TP$ & 0.151 & 0.080 & 0.525\\
\bottomrule
\end{tabular}
\end{table}

\begin{table}[h]
\caption{Study 3. Recovery of $\D_{\cdot\ell}$ by field draw in M7. The range ratio is the estimated range of the departures divided by the true range.}
\label{tab:s3fields}
\centering
\small
\begin{tabular}{l cccc cc}
\toprule
Factor & Draw 1 & Draw 2 & Draw 3 & Draw 4 & Mean & Range ratio\\
\midrule
Threat perception & 0.58 & 0.62 & 0.34 & 0.57 & 0.53 & 0.34\\
Trust & $-0.01$ & 0.49 & 0.53 & 0.35 & 0.34 & 0.58\\
Protective action & 0.64 & 0.49 & 0.71 & 0.73 & 0.64 & 0.55\\
\bottomrule
\end{tabular}
\end{table}

\begin{table}[h]
\caption{Study 3. Moran's $I$ of the evacuation intercept field.}
\label{tab:s3moran}
\centering
\small
\begin{tabular}{c cccccc}
\toprule
Draw & True & Mean field & Draw level & $90\%$ interval & Width & Coverage\\
\midrule
1 & 0.494 & 0.480 & 0.334 & $(-0.05,\ 0.70)$ & 0.75 & 0.9\\
2 & 0.286 & 0.565 & 0.456 & $(0.09,\ 0.72)$ & 0.63 & 1.0\\
3 & 0.639 & 0.646 & 0.472 & $(0.08,\ 0.76)$ & 0.68 & 0.9\\
4 & 0.770 & 0.668 & 0.458 & $(0.03,\ 0.78)$ & 0.75 & 0.6\\
\bottomrule
\end{tabular}
\end{table}

\paragraph{Conclusion} Recovery of county-specific effects of the factors affecting evacuation depends on the realized variation and pattern of the county fields $\D_{\cdot\ell}$, rather than on the factor. Because county intervals are wide, heterogeneity is better described by county covariates, as in (M3.5), and by exceedance probabilities.

\section{Study 4. Scaling the Moran basis}
\label{supp-sec:study4}

\paragraph{Changes} Relative to Study 3, five things change. The basis coefficients now have variances proportional to the eigenvalues, with three versions compared,
\begin{equation}
\begin{aligned}
&\text{Option 1, eigenvalues and no scale,} && \U_{\cdot m} = \M\bm\Lambda^{1/2}\bfpsi_m,\\
&\text{Option 2, eigenvalues with a scale,} && \U_{\cdot m} = \tau_m\M\bm\Lambda^{1/2}\bfpsi_m,\\
&\text{Option 3, Moran's $I$ and no scale,} && \U_{\cdot m} = \M\diag\big(I(\bm m_1)^{1/2},\dots,I(\bm m_q)^{1/2}\big)\bfpsi_m,
\end{aligned}
\label{eq:options}
\end{equation}
and the slope fields are treated in the same way with $\sigma_\ell$ in place of $\tau_m$. The independent county term is removed, so $\bfphi = \U_{\cdot 4}$. The departures are explained by a county covariate as in (M3.5), with $\Z$ replaced by the standardized share of households without a vehicle $\bfz_s \in \mathbb{R}^S$, and the residual basis $\M_s$ is orthogonal to $[\one,\bfz_s]$. The covariate effects $\bfxi \in \mathbb{R}^3$ are estimated in the truth fit, which has correlated latent residuals. Two models with $\R = \I_3$ are fitted. M7 has varying effects on the scaled basis only. M7zr has the covariate term plus the residual basis. For each option, five field draws are made with ten samples of $n = 5000$ each.

\paragraph{Results} Only option 2 converged. The largest structural $\Rhat$ was $1.54$ to $1.58$ for options 1 and 3 and $1.02$ for option 2. The data support fields with much less variation across counties than options 1 and 3 impose. The truth fit under option 2 gives scales of $0.10$ to $0.38$. Every $90\%$ interval excludes the value $1$ fixed in option 1, and six of seven exclude the value $0.49$ implied by option 3. The fields under option 2 are four to ten times smaller (Table~\ref{tab:s4sd}). Option 1 would make the trust effect change sign in some counties.

\begin{table}[h]
\caption{Study 4. Realized standard deviations of the true county fields, range over five draws.}
\label{tab:s4sd}
\centering
\small
\begin{tabular}{lcccc}
\toprule
Option & $\sd(\D_{\cdot\TP})$ & $\sd(\D_{\cdot\SP})$ & $\sd(\D_{\cdot\PAP})$ & $\sd(\bfphi)$\\
\midrule
1 & 0.60 to 0.86 & 0.67 to 0.81 & 0.85 to 0.97 & 0.64 to 1.29\\
2 & 0.17 to 0.20 & 0.07 to 0.09 & 0.15 to 0.17 & 0.24 to 0.49\\
3 & 0.31 to 0.44 & 0.33 to 0.40 & 0.41 to 0.48 & 0.31 to 0.63\\
\bottomrule
\end{tabular}
\end{table}

\begin{table}[h]
\caption{Study 4. Option 2, scale corrected structural coefficients pooled over $50$ samples. The paths $a_\ell$ have bias below $0.01$ and coverage $0.80$ to $0.96$.}
\label{tab:s4struct}
\centering
\small
\begin{tabular}{l c cc c cc}
\toprule
& & \multicolumn{2}{c}{Bias} && \multicolumn{2}{c}{Coverage}\\
\cmidrule{3-4}\cmidrule{6-7}
Coefficient & Truth & M7 & M7zr && M7 & M7zr\\
\midrule
$b_\SP$ & $-0.779$ & 0.035 & 0.027 && 0.94 & 0.92\\
$b_\PAP$ & 1.209 & $-0.026$ & $-0.014$ && 0.86 & 0.88\\
$b_{\IR}$ & 0.524 & 0.004 & 0.014 && 0.90 & 0.90\\
$b_\TP$ & 0.125 & 0.117 & 0.095 && 0.35 & 0.52\\
\bottomrule
\end{tabular}
\end{table}

\begin{table}[h]
\caption{Study 4. Recovery of the departures $\D$. Extreme counties are those with the largest true departures.}
\label{tab:s4svc}
\centering
\small
\begin{tabular}{ll cc cc cc}
\toprule
& & \multicolumn{2}{c}{TP} & \multicolumn{2}{c}{SP} & \multicolumn{2}{c}{PAP}\\
\cmidrule(lr){3-4}\cmidrule(lr){5-6}\cmidrule(lr){7-8}
Option & Measure & M7 & M7zr & M7 & M7zr & M7 & M7zr\\
\midrule
1 & correlation & 0.91 & 0.94 & 0.94 & 0.95 & 0.96 & 0.96\\
3 & correlation & 0.79 & 0.85 & 0.85 & 0.86 & 0.90 & 0.91\\
2 & correlation & 0.51 & 0.78 & 0.44 & 0.40 & 0.66 & 0.64\\
2 & shrinkage slope & 0.32 & 0.61 & 0.31 & 0.37 & 0.45 & 0.52\\
2 & coverage & 0.77 & 0.87 & 0.91 & 0.92 & 0.86 & 0.88\\
2 & coverage, extreme counties & 0.47 & 0.75 & 0.79 & 0.81 & 0.67 & 0.74\\
\bottomrule
\end{tabular}
\end{table}

The structural coefficients are well recovered, except that $b_\TP$ is overestimated by about its own true value in each option (Table~\ref{tab:s4struct}). Recovery of the departures follows the standard deviation of the spatial field, which is high under options 1 and 3 and moderate under option 2 (Table~\ref{tab:s4svc}). Under option 2, M7zr improves the threat perception map, the only factor with a sizable covariate effect ($\xi^\star_\TP = 0.125$), and improves coverage for all three factors, most in extreme counties. M7zr recovers $\bfxi$ with bias below $0.013$ and coverage $0.86$ to $0.94$. Leaving the covariate out of the varying effects biases $\beta_z$. Its coverage under M7 is $0.49$, $0.80$ and $0.68$ for options 1 to 3, against $0.83$, $0.94$ and $0.81$ under M7zr. Under option 2 the evacuation field is recovered with correlation $0.79$, and Moran's $I$ has a small mean absolute error ($0.02$) and narrow intervals (width $0.24$) but coverage of only $0.46$.

\paragraph{Conclusion} Option 2 is the only workable version. Removing the independent county term improves the evacuation field and its Moran's $I$ estimate compared with Study 3, and M7zr is preferred to M7.

\section{Study 5. The value of varying effects and robustness to ICAR}
\label{supp-sec:study5}

Two truths are used, each with five spatial field draws and ten samples of $n = 5000$, and both with correlated latent residuals that the fitted models ignore. The first is the option 2 truth of Study 4. The second uses the scaled ICAR prior, (M3.11) and (M3.12), for every field,
\begin{equation}
U_{cm} = \tau_m s^{-1/2} v_{mc},
\qquad
D_{c\ell} = \xi_\ell z_{s,c} + \sigma_\ell\big[s^{-1/2}\mathbf{P}_s\bm v^{D}_\ell\big]_c,
\label{eq:icartruth}
\end{equation}
with independent ICAR fields and $\bfphi = \U_{\cdot 4}$.

\paragraph{Common compared to varying effects} M6 forces a common effect for each factor and M7zr lets the effects vary across counties. When the true effects vary across the spatial domain, M6 moves the county differences elsewhere (Table~\ref{tab:s5m6}). The county covariate effect $\beta_z$ is biased by about $40\%$ of its true value, the evacuation field is inflated ($\hat\tau_4 = 0.52$ against $0.38$), the intervals for $b_\SP$ and $b_\PAP$ are $15\%$ to $20\%$ narrower than under M7zr and their coverage falls to $0.70$ to $0.78$, and $b_\TP$ gains about $0.03$ of extra bias.

\begin{table}[h]
\caption{Study 5. Option 2 truth. Scale corrected bias and $90\%$ coverage pooled over $50$ samples.}
\label{tab:s5m6}
\centering
\small
\begin{tabular}{l c cc}
\toprule
Quantity & Truth & M6 & M7zr\\
\midrule
$b_\TP$, bias and coverage & 0.125 & 0.127, 0.22 & 0.095, 0.52\\
$b_\SP$, bias and coverage & $-0.779$ & 0.046, 0.78 & 0.027, 0.92\\
$b_\PAP$, bias and coverage & 1.209 & $-0.051$, 0.70 & $-0.014$, 0.88\\
$\beta_z$, bias and coverage & $-0.152$ & 0.061, 0.66 & 0.003, 0.94\\
$\hat\tau_4$ & 0.381 & 0.52 & 0.46\\
Moran's $I$ of $\bfphi$, coverage & & 0.28 & 0.46\\
\bottomrule
\end{tabular}
\end{table}

\paragraph{ICAR Spatial structure} The ICAR truth gives almost the same main effects as option 2. Its fields have similar standard deviations across counties but weaker autocorrelation, with true Moran's $I$ of $\bfphi$ from $0.33$ to $0.66$ against $0.57$ to $0.96$ under option 2. All $50$ fits were kept (largest $\Rhat$ $1.017$, no divergences). The main conclusions do not change (Table~\ref{tab:s5icar}). Average effects, $\bfxi$ and $\beta_z$ are recovered well, the trust slope field is recovered less accurately than the other two (correlation of $0.37$ with the truth, against $0.79$ for threat perception and $0.65$ for protective action), and $b_\TP$ is again overestimated, so this bias does not come from the spatial prior. The ICAR structure recovers the evacuation spatial field scale closely ($0.244$ against $0.245$), while the basis overestimates it by $19\%$. The ICAR model gives honest intervals for Moran's $I$ (coverage $0.82$ against $0.46$), at the cost of a slightly weaker evacuation map in extreme counties.

\begin{table}[h]
\caption{Study 5. M7zr under the ICAR truth and model against M7zr under the option 2 basis.}
\label{tab:s5icar}
\centering
\small
\begin{tabular}{lcc}
\toprule
Quantity & ICAR & Option 2 basis\\
\midrule
$b_\TP$, bias and coverage & 0.126, 0.34 & 0.095, 0.52\\
$b_\SP$, bias and coverage & $-0.007$, 0.96 & 0.027, 0.92\\
$b_\PAP$, bias and coverage & $-0.045$, 0.86 & $-0.014$, 0.88\\
$b_{\IR}$, bias and coverage & 0.015, 0.94 & 0.014, 0.90\\
$\beta_z$, bias and coverage & $-0.027$, 0.88 & 0.003, 0.94\\
$\bfxi$, coverage & 0.88 to 0.96 & 0.86 to 0.94\\
$\tau_m$ and $\sigma_\ell$, coverage & 0.80 to 0.98 & 0.84 to 1.00\\
Map recovery, TP, SP, PAP & 0.79, 0.37, 0.65 & 0.78, 0.40, 0.64\\
Map coverage, TP, SP, PAP & 0.89, 0.93, 0.89 & 0.87, 0.92, 0.88\\
Map coverage in extreme counties & 0.77, 0.85, 0.74 & 0.75, 0.81, 0.74\\
$\cor(\hat\bfphi,\bfphi)$ & 0.73 & 0.79\\
$\bfphi$ coverage, all and extreme counties & 0.89, 0.72 & 0.89, 0.81\\
Moran's $I$ of $\bfphi$, error, width and coverage & 0.08, 0.36, 0.82 & 0.02, 0.24, 0.46\\
\bottomrule
\end{tabular}
\end{table}

\section{Study 6. An omitted county covariate}
\label{supp-sec:study6}

\paragraph{Design} Let $\bfz_{\mathrm{SVI}} \in \mathbb{R}^S$ be the overall Social Vulnerability Index \citep{cdcsvi2022}, and let $\std(\cdot)$ now standardise across the $48$ counties. With $\mathbf{P}_s$ as in (M3.9) for $\Z = \bfz_s$, the part of SVI not explained by vehicle access and the omitted covariate are
\begin{equation}
\bfz^{\perp} = \std\big(\mathbf{P}_s\bfz_{\mathrm{SVI}}\big),
\qquad
\bfz_o = \std\big(\varrho_S\,\bfz_s + \sqrt{1-\varrho_S^2}\,\bfz^{\perp}\big).
\label{eq:omitted}
\end{equation}
Since $\bfz^\perp$ is orthogonal to $\one$ and $\bfz_s$, the county level correlation of $\bfz_o$ and $\bfz_s$ is exactly $\varrho_S$, and $\bfz_o$ keeps the spatial pattern of SVI. Two scenarios are used, $\varrho_S = 0$ and $\varrho_S = 0.5$. For each, the option 2 truth with correlated residuals is refitted to the survey with both covariates, so that
\begin{equation}
\vartheta_i = \dots + \beta_z z_{s,c(i)} + \beta_o z_{o,c(i)} + \phi_{c(i)},
\qquad
D_{c\ell} = \xi_\ell z_{s,c} + \zeta_\ell z_{o,c} + r_{c\ell},
\label{eq:truth6}
\end{equation}
where $\beta_o$ is the effect of the omitted covariate on evacuation and $\zeta_\ell$ its effect on the effect of factor $\ell$. Because the truth fit gave $\beta_o$ almost zero, we set $\beta_o = -0.15$, the size of the vehicle effect, so that the check is informative (Table~\ref{tab:s6truth}). M7zr from Study 4 is fitted without $\bfz_o$, to five field draws with ten samples of $n = 5000$ each.

\begin{table}[h]
\caption{Study 6. True covariate effects. $\beta_o$ is fixed and the other values are posterior means from the truth fit.}
\label{tab:s6truth}
\centering
\small
\begin{tabular}{l cc c cc}
\toprule
& \multicolumn{2}{c}{$\varrho_S = 0$} && \multicolumn{2}{c}{$\varrho_S = 0.5$}\\
\cmidrule{2-3}\cmidrule{5-6}
Effect & $\bfz_s$ & $\bfz_o$ && $\bfz_s$ & $\bfz_o$\\
\midrule
Evacuation intercept ($\beta_z$, $\beta_o$) & $-0.152$ & $-0.150$ && $-0.134$ & $-0.150$\\
TP effect ($\xi_\TP$, $\zeta_\TP$) & 0.122 & 0.000 && 0.124 & 0.001\\
SP effect ($\xi_\SP$, $\zeta_\SP$) & 0.066 & 0.148 && $-0.018$ & 0.170\\
PAP effect ($\xi_\PAP$, $\zeta_\PAP$) & $-0.072$ & $-0.105$ && $-0.015$ & $-0.119$\\
\bottomrule
\end{tabular}
\end{table}

\paragraph{Bias acts through respondents} The model averages over respondents, not counties. With $\bar z^{(n)} = \sum_c (n_c/n) z_c$ a respondent weighted mean, the respondent weighted slope of $\bfz_o$ on $\bfz_s$ is
\begin{equation}
\varrho_n = \frac{\sum_{c=1}^S n_c\big(z_{o,c} - \bar z_o^{(n)}\big)\big(z_{s,c} - \bar z_s^{(n)}\big)}{\sum_{c=1}^S n_c\big(z_{s,c} - \bar z_s^{(n)}\big)^2}.
\label{eq:varrho}
\end{equation}
With equal $n_c$ this is the county level slope $\varrho_S$. The usual omitted variable argument gives
\begin{equation}
\mathbb{E}[\hat\beta_z] - \beta_z \approx \beta_o\,\varrho_n,
\qquad
\mathbb{E}[\hat\xi_\ell] - \xi_\ell \approx \zeta_\ell\,\varrho_n .
\label{eq:ovb}
\end{equation}
The result is the reverse of what the design intended (Table~\ref{tab:s6betaz}). The covariate built to be uncorrelated with $\bfz_s$ diminishes the vehicle effect by about a half, because the sample is concentrated in a few metropolitan counties and its respondent weighted slope is $-0.33$. The prediction (\ref{eq:ovb}) matches the sign of the bias in both scenarios and its magnitude to within about $0.02$, and it explains the bias in $\bfxi$ almost exactly (Table~\ref{tab:s6xi}).

\begin{table}[h]
\caption{Study 6. County level and respondent weighted slopes of $\bfz_o$ on $\bfz_s$, and predicted and observed bias in $\beta_z$.}
\label{tab:s6betaz}
\centering
\small
\begin{tabular}{l cc c ccc}
\toprule
& \multicolumn{2}{c}{Slope of $\bfz_o$ on $\bfz_s$} && \multicolumn{3}{c}{Bias in $\beta_z$}\\
\cmidrule{2-3}\cmidrule{5-7}
Scenario & Counties ($r$) & Respondents ($\varrho_n$) && Predicted & Observed & Coverage\\
\midrule
$\varrho_S = 0$ & 0.00 & $-0.33$ && $0.050$ & $0.076$ & 0.67\\
$\varrho_S = 0.5$ & 0.50 & $0.21$ && $-0.032$ & $-0.017$ & 0.90\\
\bottomrule
\end{tabular}
\end{table}

\begin{table}[h]
\caption{Study 6. Predicted and observed bias in $\xi_\ell$, with $90\%$ coverage.}
\label{tab:s6xi}
\centering
\small
\begin{tabular}{l ccc c ccc}
\toprule
& \multicolumn{3}{c}{$\varrho_S = 0$} && \multicolumn{3}{c}{$\varrho_S = 0.5$}\\
\cmidrule{2-4}\cmidrule{6-8}
& Predicted & Observed & Coverage && Predicted & Observed & Coverage\\
\midrule
$\xi_\TP$ & 0.000 & $-0.029$ & 0.88 && 0.000 & $-0.028$ & 0.86\\
$\xi_\SP$ & $-0.049$ & $-0.045$ & 0.73 && 0.036 & 0.037 & 0.78\\
$\xi_\PAP$ & 0.035 & 0.033 & 0.81 && $-0.025$ & $-0.028$ & 0.84\\
\bottomrule
\end{tabular}
\end{table}

\paragraph{Average effects and maps} The threat perception and information effects are unaffected (Table~\ref{tab:s6b}). Trust coverage falls from $0.92$ to about $0.75$. Although $\one^\top\bfz_o = 0$, the respondent weighted mean of $\bfz_o$ is $0.06$ and $0.20$ in the two scenarios, so part of $\zeta_\ell\bfz_o$ is absorbed into $b_\ell$. The residual fields do not absorb the omitted covariate. They correlate with $\zeta_\ell\bfz_o$ at only $0.02$ to $0.20$, so the trust and protective action maps lose accuracy without wider intervals, and coverage in extreme counties falls to $0.23$ to $0.44$ (Table~\ref{tab:s6fields}).

\begin{table}[h]
\caption{Study 6. Scale corrected bias and $90\%$ coverage of the average effects.}
\label{tab:s6b}
\centering
\small
\begin{tabular}{lccc}
\toprule
& Baseline (Study 4) & $\varrho_S = 0$ & $\varrho_S = 0.5$\\
\midrule
$b_\TP$ & 0.095, 0.52 & 0.104, 0.50 & 0.100, 0.46\\
$b_\SP$ & 0.027, 0.92 & 0.044, 0.75 & 0.054, 0.78\\
$b_\PAP$ & $-0.014$, 0.88 & $-0.040$, 0.85 & $-0.036$, 0.86\\
$b_{\IR}$ & 0.014, 0.90 & $-0.016$, 0.88 & $-0.014$, 0.88\\
\bottomrule
\end{tabular}
\end{table}

\begin{table}[!htbp]
\caption{Study 6. Recovery of the county fields.
The fourth row is the correlation of the estimated
departures with the true component $\zeta_\ell\bfz_o$.}
\label{tab:s6fields}
\centering
\small
\begin{adjustbox}{max width=\linewidth}
\begin{tabular}{lccc}
\toprule
& Baseline (Study 4) & $\varrho_S = 0$ & $\varrho_S = 0.5$\\
\midrule
Map recovery, TP, SP, PAP
& 0.78, 0.40, 0.64
& 0.78, 0.30, 0.54
& 0.80, 0.27, 0.61 \\

Map coverage, TP, SP, PAP
& 0.87, 0.92, 0.88
& 0.88, 0.64, 0.68
& 0.89, 0.62, 0.73 \\

Extreme county coverage
& 0.75, 0.81, 0.74
& 0.73, 0.23, 0.34
& 0.78, 0.24, 0.44 \\

Correlation with $\bfz_o$ part, SP, PAP
& 
& 0.09, 0.02
& 0.19, 0.20 \\

$\cor(\hat\bfphi,\bfphi)$
& 0.79
& 0.76
& 0.79 \\

$\bfphi$ coverage, all and extreme
& 0.89, 0.81
& 0.83, 0.71
& 0.88, 0.80 \\

$\hat\tau_4$ (truth)
& 0.455 (0.381)
& 0.472 (0.387)
& 0.485 (0.394) \\
\bottomrule
\end{tabular}
\end{adjustbox}
\end{table}

\paragraph{Conclusion} Average effects of the latent factors are robust to an omitted county covariate. County covariate effects are not, and the risk of confounding must be judged from the respondent weighted relation (\ref{eq:varrho}), not from county level correlations.

\section{Study 7. Correctly specified models with correlated factors}
\label{supp-sec:study7}

All models in Studies 1 to 6 assumed that the latent factors are independent given the covariates, $\R = \I_3$, while every truth had residual correlations of about $0.34$ between threat perception and trust, $0.45$ between threat perception and protective action and $0.25$ between trust and protective action. Study 7 asks whether estimating $\R$ removes the bias in $b_\TP$ seen in those studies. We use the two truths of Studies 4 and 5, the option 2 basis truth and the ICAR truth, with the same five field draws and the same ten samples of $n = 5000$ per draw. On each sample we fit M8zr, which is M7zr with $\R$ estimated under an $\mathrm{LKJ}(2)$ prior, with the basis or ICAR fields matching the truth. Each M8zr fit is therefore correctly specified, and it is paired with the M7zr fit on the same sample, so that differences between the two reflect only the treatment of $\R$. A fit is retained if it has no divergent transitions and $\Rhat \le 1.02$ for all structural coefficients. This kept all the $50$ basis and ICAR model fits.

\begin{table}[!htbp]
\caption{Study 7. Results when $\R$ is estimated (M8zr), against M7zr with $\R = \I_3$ on the same samples. For the average effects and $\beta_z$, each cell gives the scale-corrected bias and the $90\%$ coverage. Map recovery is the correlation between the estimated and true county effects.}
\label{tab:s7}
\centering
\small
\begin{adjustbox}{max width=\linewidth}
\begin{tabular}{l cc c cc}
\toprule
& \multicolumn{2}{c}{Basis truth} && \multicolumn{2}{c}{ICAR truth}\\
\cmidrule{2-3}\cmidrule{5-6}
Quantity & M7zr & M8zr && M7zr & M8zr\\
\midrule
$b_\TP$ & $0.095$, $0.52$ & $0.001$, $0.88$ && $0.126$, $0.34$ & $0.037$, $0.84$ \\
\midrule
$\beta_z$ & $0.003$, $0.94$ & $0.004$, $0.92$ && $-0.027$, $0.88$ & $-0.024$, $0.90$ \\
Residual correlations, coverage & & $0.85$ to $0.94$ && & $0.86$ to $0.94$ \\
Map recovery, TP, SP, PAP & $0.78$, $0.40$, $0.64$ & $0.79$, $0.38$, $0.63$ && $0.79$, $0.37$, $0.65$ & $0.79$, $0.37$, $0.65$ \\
Moran's $I$ coverage & $0.46$ & $0.48$ && $0.82$ & $0.82$ \\
\bottomrule
\end{tabular}
\end{adjustbox}
\end{table}

Estimating $\R$ removes almost all of the bias in $b_\TP$ (Table~\ref{tab:s7}). Under the basis truth the bias falls from $0.095$ to $0.001$ and the coverage of its intervals rises from $0.52$ to $0.88$. Under the ICAR truth the bias falls from $0.126$ to $0.037$ and the coverage rises from $0.34$ to $0.84$. The bias seen in Studies 1 to 6 was therefore caused by ignoring the correlation between the factors, not by the spatial part of the model. When the model treats threat perception and protective action readiness as independent, part of the effect of readiness is credited to threat perception. The residual correlations themselves are recovered with coverage between $0.85$ and $0.94$, and the biases of the other average effects change by less than $0.07$. Estimating $\R$ also leaves the county level results unchanged. The county covariate effect $\beta_z$, the recovery of the county effect maps and the coverage of Moran's $I$ are almost identical under M7zr and M8zr, so the conclusions of Studies 4 to 6 about county level quantities also hold for the correctly specified model.

\section{Additional results for the Helene survey}
\label{supp-sec:realextra}

\paragraph{Convergence} Table~\ref{tab:conv} gives the diagnostics for all six fits to the survey, three with the targeted measurement model used in the main paper and three with the standard measurement model. All fits used four chains of $1000$ warmup and $1000$ sampling iterations.

\begin{table}[h]
\caption{Convergence diagnostics for the fits to the Helene survey. Key parameters are the average effects, paths, covariate effects, scales, residual correlations and, for the targeted fits, the method factor loading.}
\label{tab:conv}
\centering
\scriptsize
\begin{tabular}{llcccccc}
\toprule
& & & Min & \multicolumn{2}{c}{Max $\Rhat$} & \multicolumn{2}{c}{Min ESS, all}\\
\cmidrule(lr){5-6}\cmidrule(lr){7-8}
Measurement & Model & Divergences & E-BFMI & Key & All & Bulk & Tail\\
\midrule
Targeted & Basis, varying effects & 0 & 0.55 & 1.006 & 1.011 & 229 & 438\\
& Basis, common effects & 0 & 0.58 & 1.006 & 1.011 & 247 & 396\\
& ICAR, varying effects & 0 & 0.46 & 1.007 & 1.012 & 235 & 320\\
\midrule
Standard & Basis, varying effects & 0 & 0.57 & 1.007 & 1.012 & 290 & 560\\
& Basis, common effects & 0 & 0.60 & 1.003 & 1.014 & 311 & 592\\
& ICAR, varying effects & 0 & 0.58 & 1.011 & 1.020 & 208 & 270\\
\bottomrule
\end{tabular}
\end{table}

\paragraph{A model with all cross-loadings} We first allowed every item to load on every factor with a $\Normal(0, 0.1^2)$ prior. This model did not converge in any of the three spatial versions (largest $\Rhat$ $2.2$ to $2.5$, smallest effective sample size about $5$). The cross-loadings between threat perception and protective action had $\Rhat$ near $2.1$ and the chains disagreed on which factor was which, while the cross-loadings of trust items on the other factors were near zero. The method factor loading for the two near duplicate trust items converged well, with posterior mean $1.41$ and interval $(1.19, 1.62)$. These results led to the targeted version in Section 3.1 of the main paper.

\paragraph{Targeted cross-loadings} Table~\ref{tab:xl} gives the cross-loadings and the method factor loading in the main model. All four are clearly nonzero and converged well.

\begin{table}[!htbp]
\caption{Cross-loadings on trust and the method factor loading in the main model (Moran basis, county varying effects, targeted measurement model). Posterior means and $90\%$ credible intervals, with the loading of each item on its own factor for comparison.}
\label{tab:xl}
\centering
\small
\begin{adjustbox}{max width=\linewidth}
\begin{tabular}{llccc}
\toprule
Item & Loads on & Loading & Own loading & $\Rhat$ \\
\midrule
TP1, likely to happen in my area
& Trust & $0.48$ $(0.37, 0.59)$ & $1.96$ & $1.000$ \\

TP4, catastrophic destruction to my area
& Trust & $0.52$ $(0.40, 0.64)$ & $2.24$ & $1.000$ \\

PAP6, full tank of gas
& Trust & $0.44$ $(0.34, 0.54)$ & $0.86$ & $1.002$ \\

SP1 and SP2
& Method factor & $1.39$ $(1.17, 1.61)$ & & $1.006$ \\
\bottomrule
\end{tabular}
\end{adjustbox}
\end{table}

\paragraph{Item correlation checks} Table~\ref{tab:ppc} counts the item pairs whose observed Spearman correlation is outside the $90\%$ posterior predictive interval. A perfectly fitting model would leave about $3$ pairs within factors and $7$ pairs across factors outside the interval.

\begin{table}[!htbp]
\caption{Posterior predictive check of item correlations.
Number of item pairs outside the $90\%$ predictive interval.}
\label{tab:ppc}
\centering
\small
\begin{adjustbox}{max width=\linewidth}
\begin{tabular}{llcc}
\toprule
Measurement & Model & Same factor (31 pairs) & Different factors (74 pairs)\\
\midrule
Targeted & Basis, varying effects & 10 & 27\\
& Basis, common effects & 9 & 30\\
& ICAR, varying effects & 10 & 28\\
\midrule
Standard & Basis, varying effects & 16 & 42\\
& Basis, common effects & 15 & 42\\
& ICAR, varying effects & 17 & 41\\
\bottomrule
\end{tabular}
\end{adjustbox}
\end{table}

\paragraph{Demographic effects} Table~\ref{tab:demog} gives the demographic effects in the main model. No interaction with gender has a $90\%$ interval that excludes zero in any equation, so the interactions are not shown.

\begin{table}[!htbp]
\caption{Demographic effects in the main model (Moran basis, county varying effects, targeted measurement model). Posterior means. An asterisk marks a $90\%$ interval that excludes zero. Reference groups are age $18$ to $24$, female, non Hispanic, white, high school or less, income below \$10{,}000 and North Carolina.}
\label{tab:demog}
\centering
\scriptsize
\begin{adjustbox}{max width=\linewidth}
\begin{tabular}{lcccc}
\toprule
Variable & Threat perception & Trust & Protective action & Evacuation \\
\midrule
Male & $-0.06$ & $-0.02$ & $0.05$ & $0.30$ \\
Age 25 to 34 & $0.10$ & $0.34^{*}$ & $0.26^{*}$ & $-0.19$ \\
Age 35 to 44 & $0.10$ & $0.40^{*}$ & $0.23$ & $-0.60^{*}$ \\
Age 45 to 54 & $-0.08$ & $0.40^{*}$ & $0.18$ & $-0.86^{*}$ \\
Age 55 to 64 & $-0.11$ & $0.74^{*}$ & $0.41^{*}$ & $-0.82^{*}$ \\
Age 65 to 74 & $-0.20$ & $0.73^{*}$ & $0.18$ & $-0.89^{*}$ \\
Age 75 and over & $-0.38^{*}$ & $0.62^{*}$ & $0.10$ & $-0.35$ \\
Hispanic & $-0.01$ & $0.00$ & $-0.02$ & $-0.11$ \\
Black & $-0.20^{*}$ & $0.07$ & $-0.19$ & $0.27$ \\
Other race & $-0.02$ & $0.23$ & $0.03$ & $0.24$ \\
Some college & $0.10$ & $0.22$ & $0.03$ & $-0.22$ \\
Associate degree & $0.02$ & $0.28^{*}$ & $0.10$ & $-0.39$ \\
Bachelor's degree & $0.12$ & $0.42^{*}$ & $0.19$ & $-0.51$ \\
Master's or higher & $0.18$ & $0.49^{*}$ & $-0.02$ & $0.47$ \\
Income \$10k to \$25k & $0.00$ & $0.11$ & $0.02$ & $-0.12$ \\
Income \$25k to \$50k & $-0.13$ & $0.22^{*}$ & $0.09$ & $-0.09$ \\
Income \$50k to \$75k & $-0.04$ & $0.36^{*}$ & $0.17$ & $-0.54^{*}$ \\
Income \$75k to \$100k & $-0.21$ & $0.44^{*}$ & $0.02$ & $0.02$ \\
Income \$100k to \$150k & $-0.11$ & $0.34^{*}$ & $0.34^{*}$ & $-0.05$ \\
Income \$150k and over & $-0.04$ & $0.73^{*}$ & $0.40^{*}$ & $-0.76^{*}$ \\
Georgia & $-0.18$ & $-0.09$ & $-0.28^{*}$ & $0.41$ \\
South Carolina & $-0.01$ & $0.07$ & $-0.17$ & $-0.27$ \\
Tennessee & $-0.21^{*}$ & $-0.11$ & $-0.24^{*}$ & $0.22$ \\
Virginia & $-0.17$ & $0.21$ & $-0.13$ & $-0.40$ \\
\bottomrule
\end{tabular}
\end{adjustbox}
\end{table}

\paragraph{Exceedance probabilities in detail} This paragraph gives the county results summarized in Section 5.4 of the main paper. Each county field is centered at zero, so for a county value $f_c$, the exceedance probability is $\Pr(f_c > 0 \mid \text{data})$, and a value passes a threshold $p$ if this probability is above $p$ or below $1 - p$. The seven county fields are the four columns of $\U$ and the three columns of $\D$, so there are $7\times 48 = 336$ county values. At the $0.9$ threshold, $10$ of the $336$ county values in the seven county fields of the main model pass. Six are in the four fields shown in the main paper. The effect of threat perception is stronger than average in Fulton County, Georgia, Anderson and Pickens Counties, South Carolina, and Smyth County, Virginia, and weaker in Yancey County, North Carolina, and the effect of protective action readiness is weaker in Carter County, Tennessee. The other four are in the county field of trust in warnings, which is higher in Hamblen and Jefferson Counties, Tennessee, and lower in McDowell and Mitchell Counties, North Carolina. Under the standard measurement model, only two values in the four mapped fields pass, both for the effect of protective action readiness. At the $0.8$ threshold, $63$ of the $336$ values pass. Trust in warnings leans lower across the western North Carolina mountain counties of Ashe, Avery, Buncombe, McDowell, Mitchell, Watauga and Yancey and higher in the East Tennessee counties of Cocke, Greene, Hamblen and Jefferson. Evacuation leans higher in Gaston, Iredell and Mecklenburg Counties and lower in Haywood, Jackson and Transylvania Counties, North Carolina. The effect of threat perception leans weaker in Buncombe, Haywood, Henderson, Madison and Yancey Counties, North Carolina, and stronger in metropolitan Atlanta, Upstate South Carolina and southwest Virginia. The flagged values for the effects of trust and readiness are scattered and form no clear pattern.

\paragraph{Local clusters of the evacuation field} We applied the local Moran test (\ref{eq:lisa}) to the evacuation intercept field of the main model in three ways. Applied once to the posterior mean map, as in Study 1, it flags $9$ counties as high high and $8$ as low low clusters at $p \le 0.1$. Since the mean map is smoother than any single draw, this overstates the evidence. Applied separately to each of the $4000$ posterior draws of $\bfphi$, the proportion of draws in which a county is flagged gives its posterior cluster probability. Applied in the same way to $4000$ fields drawn from the prior alone, it gives a baseline, the probability that a county is flagged only because the prior makes neighboring counties similar.

\begin{figure}[h]
\centering
\includegraphics[width=0.6\linewidth]{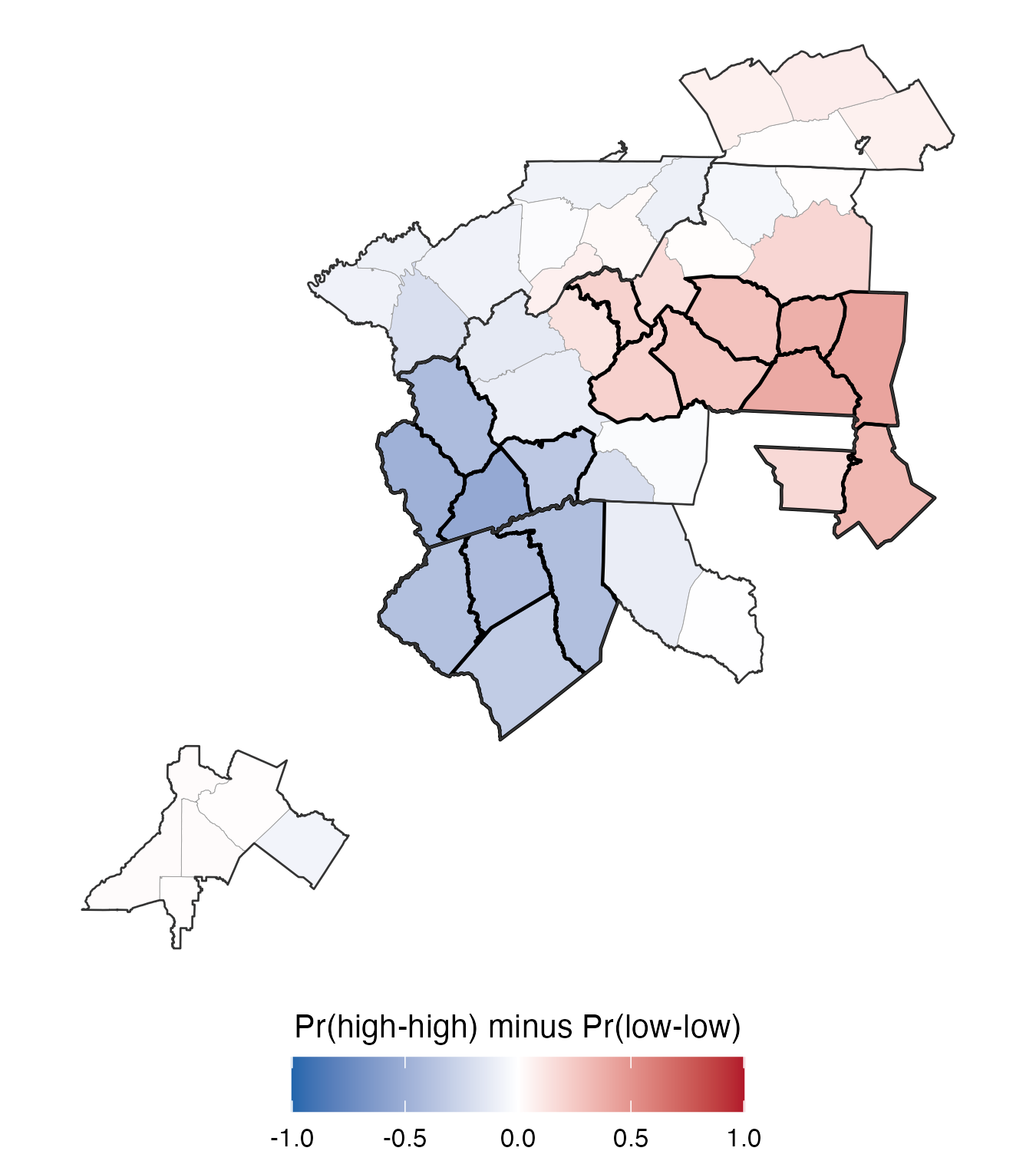}
\caption{Local Moran clusters of the evacuation intercept field in the main model. Each county is colored by the posterior probability of being a significant high-high cluster ($p \le 0.1$) minus the probability of being a significant low-low cluster, computed at every posterior draw. Under the prior alone each probability is $0.04$ to $0.22$. Outlined counties are significant clusters of the posterior mean field.}
\label{fig:clusters}
\end{figure}

Under the prior, each county is flagged with probability $0.04$ to $0.22$ for either kind of cluster. The posterior probabilities are at most $0.58$ for a low low cluster (Transylvania County, North Carolina) and $0.46$ for a high high cluster (Iredell County, North Carolina). The data raise the probability two to three times above the prior for the Charlotte area counties of Iredell, Catawba and Alexander (high high) and for Transylvania, Jackson, Haywood and Henderson Counties in western North Carolina and Pickens, Greenville and Oconee Counties in Upstate South Carolina (low low), but no county comes close to $0.9$ (Figure~\ref{fig:clusters}). The clusters in the posterior mean map therefore mostly reflect its smoothness, as in Study 1, where clusters of the posterior mean field changed from one simulated sample to the next.

The global Moran's $I$ of $\bfphi$ has posterior mean of $0.75$ and $90\%$ interval $(0.60, 0.91)$, against $(0.60, 0.90)$ under the prior, so with weak data it stays where the prior puts it. Therefore, the survey carries no information about the overall spatial autocorrelation of evacuation.

\end{document}